\documentclass[a4paper,11pt]{article}
\usepackage{jcappub} 
\usepackage{booktabs}
\usepackage{siunitx}
\usepackage{hyperref}
\usepackage{lineno}
\usepackage{multirow}
\usepackage{graphicx}
\usepackage{subcaption}
\usepackage{xcolor}
\usepackage{longtable}

\arxivnumber{1234.56789} 
\title{\boldmath A posterior-predictive perspective on CMB and DESI consistency}

\author[a,b]{Marco Bonici,}
\author[a,b]{Will J. Percival,}
\author[c]{Nadir El Ariny,}
\author[a]{Ethan Smith}

\affiliation[a]{Department of Physics and Astronomy, University of Waterloo,
200 University Ave W, Waterloo, ON N2L 3G1, Canada}
\affiliation[b]{Perimeter Institute for Theoretical Physics,
31 Caroline St.\ North, Waterloo, ON N2L 2Y5, Canada}
\affiliation[c]{Dipartimento di Fisica ``Aldo Pontremoli'', Universit\`a degli
Studi di Milano, Via Celoria 16, 20133 Milano, Italy}
\emailAdd{mbonici@uwaterloo.ca}

\abstract{
We investigate the posterior predictive consistency of cosmic microwave background (CMB) and Dark Energy Spectroscopic Instrument (DESI) second data release baryon acoustic oscillation (BAO) measurements using the leave-one-out probability integral transform (LOO--PIT). We consider three high-$\ell$ CMB likelihoods, \texttt{Plik}, \texttt{HiLLiPoP}, and \texttt{HiLLiK}, and quantify departures from predictive calibration using a dependence-aware pointwise calibration test. We find no significant inconsistencies within flat $\Lambda$CDM for CMB-only analyses. Combining CMB with DESI BAO within flat $\Lambda$CDM, however, leads to significant departures from posterior predictive calibration, as expected given the known tension between the matter densities recovered from each dataset individually. We investigate how a mis-measurement of either the optical depth to reionization, $\tau$, or the lensing amplitude, would affect this conclusion from the LOO-PIT test. Replacing the low-$\ell$ polarization constraint on $\tau$ with a prior centered at $\tau=0.09$ restores predictive calibration, bringing the inferred $\Omega_m$ closer to the DESI value. Allowing a larger or freely varying phenomenological lensing amplitude $A_{\rm lens}$ similarly restores predictive calibration. Our posterior predictive checks therefore show that CMB--DESI consistency under the  $\Lambda$CDM model is sensitive to \textit{both} the assumed optical depth and lensing amplitude, such that a miscalibration of either in the CMB data could account for the observed tension, without extending the cosmological model to include evolving dark energy. 
}

\begin{document}
\maketitle
\flushbottom

\section{Introduction}
The standard cosmological model, flat $\Lambda$CDM with minimal neutrino mass, continues to provide an excellent fit to a wide range of observations, including the cosmic microwave background (CMB)~\cite{2013ApJS..208...19H, aghanim2020, AtacamaCosmologyTelescope:2025blo, SPT-3G:2025bzu}, large–scale structure ~\cite{BOSS:2015ewx, DESI:2025fxa, DES:2005dhi, Wright:2024qvd, DES:2026fyc, desi2025, DES:2026jmi},
and Supernovae (SN) measurements~\cite{Brout:2022vxf, DES:2024jxu}.\ 
At the same time, increasingly precise measurements have exposed a network of mild but intriguing discrepancies between measurements of the Hubble constant, the amplitude of density perturbations, and the matter density within the $\Lambda$CDM model from different experiments~\cite{Verde:2023lmm, Green:2024xbb, Elbers:2025vlz, KiDS:2020suj, DESI:2024mwx, DESI:2024hhd, desi2025, DES:2026jmi}. 

Of particular recent interest is the matter density discrepancy as this might indicate a preference for an exotic model for Dark Energy (DE). The \textit{Planck} CMB data \cite{aghanim2020} and the Dark Energy Spectroscopic Instrument (DESI) baryon acoustic oscillation (BAO) measurements \cite{desi2025} are both consistent with $\Lambda$CDM when fitted independently. However, the values of the matter density $\Omega_M$ recovered are inconsistent at a level between 2 and 3 $\sigma$, depending on the considered likelihood combination. Freeing the  equation of state of DE from the constraints of $\Lambda$ allows the projection distance to each data set to alter, reconciling the observed positions of the acoustic features predicted using the same matter density~\cite{DESI:2024hhd, DESI:2024mwx, desi2025}. At the same time, this tension within flat $\Lambda$CDM can affect the neutrino mass determination, with an unphysical preference from cosmological measuremenets for a negative neutrino mass~\cite{Elbers:2024sha, Elbers:2025vlz}.

The evolving DE solution to the matter density problem remains controversial given the longevity and simplicity of $\Lambda$CDM~\cite{Efstathiou:2024dvn}, and the fact that the evidence for it comes from differences between multiple experiments, rather than from a single measurement. In addition, the data reveal a striking coincidence when fitted with a $\Lambda$CDM model: the DESI data predict the same first peak position in the CMB as that seen by \textit{Planck}. This requires a balance between sound horizon and angular diameter distance to the last-scattering surface, $r_s/D_A(z_{\rm LSS})$ and there is no a priori reason why this ``special'' value would be seen if $\Lambda$CDM were not correct. The need to keep $r_s/D_A(z_{\rm LSS})$ fixed in evolving DE fits to DESI+\textit{Planck}, explains why single parameter extensions to $\Lambda$CDM do not provide sufficient freedom to reconcile the observations, as they cannot alter the cosmological expansion between CMB and DESI redshifts required to change the projection without also affecting $D_A(z_{\rm LSS})$. Two parameter extensions such as the CPL model~\cite{Chevallier:2000qy, Linder:2002et} have the flexibility required, but require a crossing of the $w=-1$ phantom divide. 

In this context, a lot of attention has been recently given to the measurement of the optical depth to reionization, $\tau$, which sets the overall suppression of primary CMB anisotropies and therefore calibrates the primordial fluctuation amplitude $A_{\rm s}$ and the late–time clustering amplitude inferred from CMB data. When jointly fitting to CMB lensing and high-$\ell$ primary CMB data, $\tau$ and $\Omega_M$ are negatively correlated within $\Lambda$CDM. Thus a high value of $\tau$ can favour a low value of $\Omega_M$ coming from the CMB, bringing CMB and DESI results into better agreement \cite{sailer2025, jhaveri2025}. 
\textit{Planck}’s low–$\ell$ polarization likelihood yields a value, $\tau \simeq 0.055$–$0.06$, with of order ten per cent fractional uncertainty, and this measurement has become the de facto prior in most modern cosmological analyses~\cite{aghanim2020}.\ 
However, it is based on a small number of large–scale modes, is highly sensitive to foreground modelling, map–making, and systematics control, and is therefore widely regarded as the weakest link in the otherwise precise CMB parameter chain~\cite{Pagano:2019tci, deBelsunce:2021mec, Kageura:2026ryq}.\ 

Historically, other probes have favoured somewhat higher values of the reionization optical depth.\ 
The WMAP nine–year polarization data, for instance, preferred $\tau \sim 0.09$ with larger uncertainties~\cite{2013ApJS..208...19H}, and early \textit{Planck} analyses with less aggressive systematics mitigation were also consistent with higher $\tau$ values~\cite{Planck:2015fie}.\ 
Independent astrophysical constraints – such as the Gunn–Peterson trough in the Ly$\alpha$ forest of $z \gtrsim 6$ quasars~\cite{Fan:2006dp, McGreer:2014qwa, Durovcikova:2024nzi}, the evolving luminosity function of high–redshift galaxies~\cite{Robertson:2015uda, Bouwens:2015vha}, and limits on the patchy kinetic Sunyaev–Zel’dovich (kSZ) signal~\cite{Planck:2016mks, SPT:2020psp, MacCrann:2024ahs} – primarily constrain the timing and duration of reionization, and are broadly compatible with both low and moderately higher $\tau$ once modelling uncertainties in the ionizing sources and sinks are taken into account.\ 
More recently, there has been growing interest in approaches to constrain $\tau$ independently of low-multipole CMB $EE$ polarization measurements. These methods either infer $\tau$ indirectly through combinations of CMB lensing, galaxy clustering, and galaxy–CMB cross-correlations, or seek to constrain it using small-scale CMB temperature and polarization anisotropies, thereby avoiding reliance on the large-scale $E$-mode reionization signal~\cite{sailer2025, jhaveri2025}.
At the same time, recent studies that provided different, CMB-based avenues to the measurement of $\tau$ have shown that it is difficult to change the outcome of its measurement~\cite{Pagano:2019tci, Genesini:2026lmg}.

In parallel, considerable attention has been devoted to the so-called CMB lensing anomaly, commonly parametrized through the phenomenological parameter $A_{\rm lens}$ (also denoted $A_L$), originally introduced in~\cite{Calabrese:2008rt}. This parameter rescales the lensing-potential power spectrum when computing the lensed CMB temperature and polarization spectra. While $A_{\rm lens}=1$ is expected within $\Lambda$CDM, the \textit{Planck} high-$\ell$ spectra have shown a preference for $A_{\rm lens}>1$, corresponding to enhanced smoothing of the acoustic peaks~\cite{aghanim2020}. The significance of this preference depends on the adopted CMB likelihood~\cite{Rosenberg:2022sdy,Tristram:2023haj}, and is not corroborated by independent CMB lensing reconstructions~\cite{Carron:2022eyg}. Allowing $A_{\rm lens}$ to vary introduces additional degeneracies with $\Omega_M$ and $A_{\rm s}$, which control the amplitude of the lensing. In particular, a higher $A_{\rm lens}$ can compensate for the reduced physical lensing amplitude associated with a lower matter density, potentially bringing CMB and DESI constraints into better agreement.


More recent analyses have substantially reduced the significance of the lensing anomaly. In particular, the reanalysis of the \textit{Planck} PR4/NPIPE maps using the CamSpec likelihood yielded $A_{\rm lens}=1.095\pm0.056$, while the independent HiLLiPoP analysis found $A_{\rm lens}=1.039\pm0.052$, fully consistent with unity within $1\sigma$~\cite{Rosenberg:2022sdy,Tristram:2023haj}. These results highlight the sensitivity of the inferred lensing amplitude to the treatment of foregrounds, sky masks, calibration, and likelihood construction, suggesting that the original excess may not represent a genuine physical departure from $\Lambda$CDM. Furthermore, independent measurements from the Atacama Cosmology Telescope (ACT) DR6 temperature and polarization power spectra show no significant preference for excess lensing~\cite{AtacamaCosmologyTelescope:2025blo}. Direct lensing reconstructions provide an additional consistency check: the \textit{Planck} PR4 reconstruction measures an amplitude of $1.004\pm0.024$ relative to the \textit{Planck} 2018 best-fit cosmology~\cite{Carron:2022eyg}, while the combined ACT, SPT, and \textit{Planck} lensing reconstruction yields $A_{\rm lens}^{\rm recon}=1.025\pm0.017$ relative to the best-fit \textit{Planck}--ACT cosmology~\cite{ACT:2025qjh}. Although allowing $A_{\rm lens}$ to vary can appreciably affect cosmological parameter constraints and their comparison with late-time probes, the growing agreement among independent measurements and updated likelihoods suggests that the original \textit{Planck} lensing anomaly is more plausibly associated with analysis-dependent effects or statistical fluctuations than with a physical enhancement of gravitational lensing.

In this paper we investigate the internal consistency of CMB and DESI datasets. Most existing consistency studies of \textit{Planck} and related datasets have relied on global goodness–of–fit statistics such as the $\chi^2$, or on the response of cosmological constraints to removing or down–weighting subsets of the data, for example specific multipole ranges or derived likelihood components~\cite{sailer2025, jhaveri2025}. While such approaches are useful, they are intrinsically coarse. A single $\chi^2$ statistic compresses the full data vector into one number, and its usual calibration relies on assumptions that may fail in realistic analyses~\cite{wald1943tests, Herold:2024enb}. For nested models, such as $\Lambda$CDM within $w_0w_a$CDM at $(w_0,w_a)=(-1,0)$, Wilks' theorem would imply that the likelihood-ratio $\Delta \chi^2$ is asymptotically distributed as $\chi^2_2$ under the null hypothesis. This is a useful local frequentist diagnostic of preference for the extended model, but only when the statistic is genuinely based on maximum-likelihood estimates. If the comparison instead uses maximum-a-posteriori points, or an effective $\chi^2$ including non-negligible Gaussian penalties, the statistic is no longer a pure likelihood-ratio statistic and its null distribution is not generically $\chi^2_2$~\cite{Wilks:1938dza}. The resulting preference is then prior-dependent unless calibrated with simulations using the same likelihood, priors, and fitting procedure.

A further subtlety appears when parameters are restricted by hard boundaries. For quantities such as the neutrino mass sum $M_\nu$, and more generally whenever the constrained best fit can lie on the boundary of the allowed parameter space, the usual interior-point asymptotics fail. Even for Gaussian data, the minimized $\chi^2$ need not follow the nominal $\chi^2_{n-p}$ distribution: its law depends on which constraints become active and, in general, on the unknown true parameter values. Consequently, a $p$-value obtained from the nominal $\chi^2$ reference distribution can be miscalibrated and should instead be validated using boundary-aware asymptotics or simulation \cite{self1987asymptotic,feldman1998unified,gelman1996posterior, protassov2002statistics}.

The statistical literature has recently introduced more refined posterior predictive checks designed to probe model mis–specification and dataset inconsistencies with higher sensitivity than classical $\chi^{2}$ tests. One such method is the Leave–One–Out Probability Integral Transform (LOO–PIT), which combines leave–one–out cross–validation with the probability integral transform to construct, for each data point, a posterior predictive distribution conditioned on all the remaining data, and then maps the observed value through its corresponding cumulative distribution~\cite{vehtari2017}. For a correctly specified model and well–calibrated uncertainties, the resulting ensemble of LOO–PIT values is expected to follow a known “baseline” distribution (often close to uniform), while characteristic departures—such as troughs, peaks, or tilted shapes in the kernel–density estimate—encode under– or over–dispersion and coherent biases that can be difficult to diagnose with $\chi^{2}$ alone.

LOO–PIT has already been demonstrated in controlled toy problems and in realistic astrophysical applications, for example in the detection and characterization of emission–line interloper contamination in BAO measurements, where it was shown to be complementary to $\chi^{2}$ in its sensitivity to different classes of modelling failures~\cite{nguyen2024}. In particular, while $\chi^{2}$ excels at flagging isolated outliers and sharp localized features, LOO–PIT gains power as the contamination increasingly resembles a small but coherent bias across many data points, a regime that is highly relevant for precision cosmology. 

In this paper, we adapt and apply the LOO--PIT framework to CMB power-spectrum likelihoods and to the joint analysis of CMB and DESI data in order to perform a detailed, posterior-level assessment of data-set consistency within $\Lambda$CDM. Our goals are twofold. First, we seek a conceptually clean and statistically powerful test of the internal consistency of current CMB and DESI observations, including \textit{Planck}, ACT, SPT, and their combinations with DESI. Second, we aim to assess the sensitivity of those results on the inferred value of $\tau$ and $A_L$. By leveraging LOO--PIT, we provide a complementary perspective on the robustness of CMB- and DESI-based cosmological inferences and on the interpretation of apparent posterior-level tensions.

This paper is structured as follows. In Sec.~\ref{sec:methodology}, we describe the LOO--PIT framework and the statistical tests used to quantify the level of agreement. In Sec.~\ref{sec:data}, we present the data sets employed in our analysis and the combinations considered. In Sec.~\ref{sec:results}, we report the results of applying the LOO--PIT methodology to these data sets and discuss their implications. Finally, we summarize our findings in Sec.~\ref{sec:conclusions}.
 
\section{Methodology}
\label{sec:methodology}

We use LOO--PIT as a posterior predictive check of the joint description provided by a cosmological model, the adopted likelihoods and covariance matrices, and the chosen data combination. The null hypothesis is that this description is \emph{posterior predictively calibrated}: each measurement, when withheld, is a typical draw from the predictive distribution implied by all the others. A rejection signals a problem somewhere in this chain (the cosmological model, a likelihood, a covariance, or the combination of datasets) but does not by itself identify which. The method combines Bayesian leave-one-out cross-validation with the probability integral transform, and is sensitive both to mis-calibrated uncertainties and to small coherent biases that a single global $\chi^2$ can miss~\cite{gelman1996posterior, vehtari2017, nguyen2024}.

\subsection{Leave-one-out predictive distributions}
\label{subsec:loo_predictive}

Consider the full data vector $\mathbf{y}=\{y_i\}_{i=1}^{N}$ of the data combination under consideration, and let $\theta$ denote the full set of cosmological and nuisance parameters, with posterior $p(\theta\mid\mathbf{y})$. Denoting by $\mathbf{y}_{-i}$ the data with $y_i$ removed, the leave-one-out predictive distribution for $y_i$ is
\begin{equation}
p(y_i \mid \mathbf{y}_{-i}) = \int p(y_i \mid \theta, \mathbf{y}_{-i})\, p(\theta \mid \mathbf{y}_{-i})\, \mathrm{d}\theta\,,
\label{eq:loo_predictive}
\end{equation}
which quantifies how well the model, constrained by all other data points, predicts the withheld one.

In this paper, as in their original analyses, the likelihoods whose data enter $\mathbf{y}$ are assumed to be multivariate Gaussian with fixed, non-diagonal covariance, $\mathbf{y}\mid\theta \sim \mathcal{N}\!\left(\boldsymbol{\mu}(\theta), \boldsymbol{\Sigma}\right)$. The data points are therefore not conditionally independent given $\theta$, and the first factor in Eq.~\eqref{eq:loo_predictive} is the Gaussian conditional of $y_i$ on the remaining data rather than $p(y_i\mid\theta)$~\cite{sundararajan2001, burkner2020}. Writing $\mathbf{Q}=\boldsymbol{\Sigma}^{-1}$ and $\mathbf{g}(\theta)=\mathbf{Q}\,[\mathbf{y}-\boldsymbol{\mu}(\theta)]$, this conditional has mean and variance
\begin{equation}
\tilde\mu_i(\theta) = y_i - \frac{g_i(\theta)}{Q_{ii}}\,, \qquad
\tilde\sigma_i^2 = \frac{1}{Q_{ii}}\,,
\label{eq:gaussian_conditional}
\end{equation}
where $\tilde\mu_i$ does not depend on $y_i$, and a single inversion of $\boldsymbol{\Sigma}$ serves all $N$ data points.

The LOO--PIT value of $y_i$ is the cumulative distribution function (CDF) of its leave-one-out predictive, evaluated at the observed value,
\begin{equation}
L_i = F_i(y_i) = \int_{-\infty}^{y_i} p(\tilde y \mid \mathbf{y}_{-i})\, \mathrm{d}\tilde y \;\in\; [0,1]\,,
\label{eq:loo_pit}
\end{equation}
which we compute for every element of $\mathbf{y}$.
Recomputing $p(\theta\mid\mathbf{y}_{-i})$ for each $i$ would require $N$ separate posterior samplings. Instead, we reweight the $S$ draws $\theta^{(s)}$ from the full posterior by importance sampling, with raw ratios $r_i^{(s)} = 1/p\big(y_i \mid \mathbf{y}_{-i}, \theta^{(s)}\big)$. To stabilise the estimate, we use Pareto-smoothed importance sampling (PSIS), which fits a generalized Pareto distribution to the upper tail of the ratios~\cite{zhang2009} and replaces the largest ratios with smoothed values~\cite{vehtari2015}. With normalised smoothed weights $w_i^{(s)}$, the LOO--PIT values follow as
\begin{equation}
L_i \simeq \sum_{s=1}^{S} w_i^{(s)}\, \Phi\!\left(\frac{y_i - \tilde\mu_i(\theta^{(s)})}{\tilde\sigma_i}\right),
\label{eq:loo_pit_psis}
\end{equation}
where $\Phi$ is the standard normal CDF. The estimated Pareto shape parameter $\hat k_i$ provides a per-point reliability diagnostic: for $\hat k_i > 0.7$ the importance-sampling estimate is unreliable and the point would require an exact refit\footnote{In this work, we ran long chains to ensure a large effective sample size, and verified that $\hat k_i < 0.7$ for every data point in all the configurations considered, so no refits were required.}~\cite{vehtari2015}. 

Under the null hypothesis, each $L_i$ is approximately uniformly distributed on $[0,1]$~\cite{vehtari2017}. Departures from uniformity have characteristic shapes. An excess of values near both 0 and 1 means the observed data scatter more than predicted, i.e.\ the predictive distributions are too narrow (underestimated uncertainties). A deficit near 0 and 1, with values concentrated around 0.5, means they are too wide (overestimated uncertainties). An asymmetric excess at one end indicates a coherent bias: an excess near 1 (0) means the observations lie systematically above (below) the model predictions. Because the $L_i$ retain the sign of each residual relative to its predictive distribution, LOO--PIT is particularly sensitive to small offsets shared by many data points, rather than only to isolated outliers. We refer the reader to~\cite{vehtari2017, nguyen2024} for further details\footnote{An accessible presentation of the methodology with a worked example is available at \url{https://www.marcobonici.com/blog/loo_pit/}.}.

\subsection{Testing uniformity under dependence}
\label{subsec:dependence_aware_test}

Although each $L_i$ is marginally close to uniform, the $L_i$ are not independent. The predictive distributions for different data points are conditioned on almost identical data and are estimated from the same posterior draws\footnote{This dependence is distinct from the non-factorizability addressed by Eq.~\eqref{eq:gaussian_conditional}: the latter concerns the form of each pointwise predictive, the former the joint behaviour of the resulting $L_i$.}. Standard goodness-of-fit tests, such as the one-sample Kolmogorov--Smirnov (KS) test against $\mathcal{U}(0,1)$, assume independent values and are therefore not calibrated for LOO--PIT~\cite{tesso2026}. In our application the dependence makes the KS test conservative: as shown by the simulations described below, it rejects a correctly specified model less often than its nominal rate, at a corresponding cost in power.

The dependency aware uniformity test we employ, following~\cite{tesso2026}, is the pointwise order tests combination (POT-C). Let
\begin{equation}
L_{(1)} \leq L_{(2)} \leq \cdots \leq L_{(N)}
\end{equation}
be the order statistics of the LOO--PIT values. For an independent uniform reference sample, the $j$-th order statistic follows
\begin{equation}
L_{(j)} \sim \mathrm{Beta}(j, N+1-j)\,,
\end{equation}
which assigns to each quantile a local, two-sided $p$-value
\begin{equation}
p_j = 2\min\!\left[ B_{j,N+1-j}\!\left(L_{(j)}\right),\; 1 - B_{j,N+1-j}\!\left(L_{(j)}\right) \right],
\label{eq:pointwise_beta_pvalue}
\end{equation}
where $B_{j,N+1-j}$ is the CDF of a $\mathrm{Beta}(j,N+1-j)$ variable. Small $p_j$ indicate a local departure from uniformity around the corresponding quantile. Rather than combining these strongly dependent local $p$-values under an independence assumption, we aggregate them with the Cauchy combination rule~\cite{liu2018cauchycombinationtestpowerful},
\begin{equation}
T_{\rm CCT} = \frac{1}{N} \sum_{j=1}^{N} \tan\!\left[\pi\left(\frac{1}{2} - p_j\right)\right],
\label{eq:cauchy_statistic}
\end{equation}
and obtain the global $p$-value from the upper tail of a standard Cauchy distribution,
\begin{equation}
p_{\rm POT\text{-}C} = 1 - F_{\rm Cauchy}(T_{\rm CCT}) = \frac{1}{2} - \frac{1}{\pi}\arctan(T_{\rm CCT})\,.
\label{eq:pct_pvalue}
\end{equation}

Two properties of this construction matter for interpreting our results. First, the tail of the Cauchy combination is robust to arbitrary dependence among the $p_j$~\cite{liu2018cauchycombinationtestpowerful}, but the Beta reference is exact only for independent values, so the calibration of the full procedure on LOO--PIT values must be verified empirically. Second, the Cauchy approximation is accurate in the tail, i.e.\ for small $p_{\rm POT\text{-}C}$. Values of $p_{\rm POT\text{-}C}$ well above the significance threshold indicate no detected miscalibration, but should not be ranked or compared as graded evidence of agreement.

We verified the calibration of both tests with 1{,}000 synthetic data realizations generated with the pre-marginalized \textit{Planck} 2018 \texttt{Plik-lite} CMB likelihood~\cite{planck2018likelihoods}, with a fiducial \textit{Planck} 2018 $\Lambda$CDM cosmology as the truth and no injected systematic effects. Each realization was analysed independently, with its own posterior sampling followed by the same PSIS-LOO and testing pipeline applied to the real data. At a nominal significance of $\alpha = 0.05$, the KS test rejects the null in only $0.2\%$ of realizations, more than an order of magnitude below the nominal rate, while POT-C rejects in $\simeq 4\%$, consistent with the nominal $5\%$ given the binomial uncertainty of $\simeq 0.7\%$ on the rejection rate. These null simulations establish the false-positive behaviour of the two tests; the higher power of POT-C relative to independence-based uniformity tests against departures from calibration is demonstrated in~\cite{tesso2026}. In the following we report both $p$-values: the KS test for comparison with familiar uniformity diagnostics, and POT-C as our primary test.

\section{Datasets and Likelihoods}
\label{sec:data}

In this section we describe the datasets and likelihoods that we will employ in this paper.

Specifically, we use:

\begin{itemize}

    \item \textbf{DESI DR2 BAO:} the Baryon Acoustic Oscillation (BAO) measurements from the second data release (DR2) of DESI~\cite{desi2025}.

    \item \textbf{\textit{Planck} low-$\ell$ polarization (\texttt{LoLLiPoP}):} the \textit{Planck} PR4 low-$\ell$ polarization likelihood, \texttt{LoLLiPoP}, based on the reprocessed NPIPE maps and covering the $EE$ polarization spectrum at multipoles $2\leq\ell\leq29$~\cite{Tristram:2023haj}. This likelihood constrains the optical depth to reionization, $\tau$, through the large-scale $E$-mode polarization signal, thereby breaking the degeneracy between $\tau$ and the primordial scalar amplitude $A_{\rm s}$ in high-$\ell$ CMB measurements.

    \item \textbf{\textit{Planck} PR3 (\texttt{Plik}):} the \textit{Planck} 2018 PR3 high-$\ell$ temperature and polarization likelihood, based on the \texttt{Plik} implementation and including the $TT$, $TE$, and $EE$ angular power spectra~\cite{aghanim2020}. This constitutes the reference \textit{Planck} likelihood against which we compare alternative treatments of the CMB data.

    \item \textbf{\textit{Planck} PR4 (\texttt{HiLLiPoP}):} the \texttt{HiLLiPoP} high-$\ell$ likelihood based on the reprocessed \textit{Planck} PR4/NPIPE temperature and polarization maps~\cite{Tristram:2023haj}. Compared with the PR3 \texttt{Plik} implementation, this likelihood employs updated data processing, sky masks, and foreground modelling, providing an independent treatment of the \textit{Planck} high-$\ell$ spectra and a useful consistency check of the inferred cosmological parameters.

    \item \textbf{Joint CMB (\texttt{HiLLiK}):} the combined analysis of \textit{Planck} PR4, Atacama Cosmology Telescope (ACT) DR6, and South Pole Telescope (SPT-3G) temperature and polarization data developed in~\cite{Tristram:2025you}. This analysis employs a unified likelihood with a consistent treatment of galactic and extragalactic foregrounds across the three experiments, together with their respective instrumental systematic effects. The combination exploits the complementary angular coverage and sensitivity of the experiments, providing robust cosmological constraints while allowing the impact of foreground-modelling assumptions to be assessed.

    \item \textbf{Joint CMB lensing:} the combined CMB lensing-potential power-spectrum measurements from ACT DR6, SPT-3G, and \textit{Planck} PR4, following the joint analysis of~\cite{ACT:2025qjh}. The combination accounts for the correlations between the individual lensing measurements and provides a high-precision determination of the projected matter distribution. Unlike the lensing information inferred indirectly from the smoothing of the primary CMB acoustic peaks, these measurements are obtained from the reconstruction of the CMB lensing potential, providing an independent probe of structure growth and the late-time matter distribution.

\end{itemize}

Unless otherwise stated, we work within the baseline $\Lambda$CDM model, fixing the sum of neutrino masses to $M_\nu=0.06\,\mathrm{eV}$. We sample six cosmological parameters: $\ln(10^{10}A_{\rm s})$, $n_{\rm s}$, $H_0$, $\omega_{\rm b}$, $\omega_{\rm c}$, and $\tau$, adopting broad uniform priors and nuisance parameters priors as in the original papers. Theoretical predictions for CMB and DESI observables are computed using \texttt{Capse.jl}~\cite{Bonici:2023xjk} and \texttt{Effort.jl}~\cite{Bonici:2025ltp}, respectively. Posterior sampling is performed with \texttt{Turing.jl}~\cite{10.1145/3711897}, while statistical diagnostics are computed with \texttt{arviz}~\cite{Martin2026}.

We investigate the impact of $\tau$ and $A_{\rm lens}$ through several variations of the baseline analysis. For $\tau$, we first compare CMB fits with and without low-$\ell$ \textit{EE} polarization data. When excluding these data, we also consider three Gaussian priors centered at $\tau=0.06$, $0.09$, and $0.12$, all with $\sigma_\tau=0.0086$, following Ref.~\cite{sailer2025}. For $A_{\rm lens}$, we consider both a free parameter with a uniform prior and analyses in which it is fixed to values different from unity.

We repeat these analyses with the addition of DESI DR2 BAO data. For the joint CMB+BAO dataset, we also consider the $w_0w_a$CDM extension, allowing the DE equation of state to evolve as $w(a)=w_0+w_a(1-a)$. For each configuration, we assess the predictive consistency of the \textit{Planck} spectra using LOO-PIT, testing the resulting distributions against the expected uniform distribution. This allows us to examine how the different cosmological assumptions affect both parameter inference and the consistency of the CMB measurements.

\section{Results}
\label{sec:results}
We now use the LOO--PIT diagnostic as a test of internal consistency for the data combinations and models described in Section~\ref{sec:data}. The null hypothesis is that, under the assumed cosmological model, the full analysis pipeline is posterior predictively calibrated: the adopted likelihoods, covariance estimates, data-reduction choices, and dataset combinations jointly produce leave-one-out predictive distributions consistent with the observed data. Accordingly, the $p$-values reported below can be used to reject this joint null hypothesis, by detecting departures of the LOO-PIT draws from the uniform distribution between 0 and 1.


\begin{table*}[!t]
\centering
\begingroup
\footnotesize
\sisetup{table-number-alignment=center,round-mode=places,round-precision=4}
\renewcommand{\arraystretch}{0.96}
\begin{tabular*}{\textwidth}{@{}p{0.40\textwidth}@{\extracolsep{\fill}}*{4}{S[table-format=1.4]}@{}}
\toprule
 & \multicolumn{2}{c}{\textbf{CMB only}} & \multicolumn{2}{c}{\textbf{CMB + BAO}} \\
{Likelihood} & {KS} & {POT-C} & {KS} & {POT-C} \\
\midrule
\addlinespace[0.2ex]
\multicolumn{5}{@{}l}{\textit{Baseline ($\Lambda$CDM + low-$\ell$ EE)}} \\
\texttt{Plik} & 0.6617 & 0.3047 & 0.3549 & {\color{red}0.0057} \\
\texttt{HiLLiPoP} & 0.8971 & 0.1051 & 0.5809 & {\color{red}0.0223} \\
\texttt{HiLLiK} & 0.8514 & 0.3132 & 0.2322 & {\color{red}0.0165} \\
\addlinespace[0.2ex]
\multicolumn{5}{@{}l}{\textit{Without low-$\ell$ EE}} \\
\texttt{Plik} & 0.9732 & 0.3896 & 0.9822 & 0.3012 \\
\texttt{HiLLiPoP} & 0.9645 & 0.2907 & 0.5668 & 0.1606 \\
\texttt{HiLLiK} & 0.8329 & 0.2769 & 0.8824 & 0.3693 \\
\addlinespace[0.2ex]
\multicolumn{5}{@{}l}{\textit{Including low-$\ell$ EE; free $A_{\rm lens}$}} \\
\texttt{Plik} & 0.4045 & 0.2180 & 0.1729 & 0.1277 \\
\texttt{HiLLiPoP} & 0.9707 & 0.2981 & 0.1939 & 0.1375 \\
\texttt{HiLLiK} & 0.5803 & 0.1951 & 0.1286 & 0.1098 \\
\addlinespace[0.2ex]
\multicolumn{5}{@{}l}{\textit{Including low-$\ell$ EE; fixed $A_{\rm lens}=0.8$}} \\
\texttt{Plik} & 0.9150 & 0.3020 & {\color{red}0.0357} & {\color{red}0.0038} \\
\texttt{HiLLiPoP} & 0.6650 & 0.2749 & {\color{red}0.0332} & {\color{red}0.0064} \\
\texttt{HiLLiK} & 0.7403 & 0.2988 & {\color{red}0.0497} & {\color{red}0.0057} \\
\addlinespace[0.2ex]
\multicolumn{5}{@{}l}{\textit{Including low-$\ell$ EE; fixed $A_{\rm lens}=1.2$}} \\
\texttt{Plik} & 0.4939 & 0.2333 & 0.2597 & 0.1142 \\
\texttt{HiLLiPoP} & 0.4330 & 0.1184 & 0.2658 & 0.0570 \\
\texttt{HiLLiK} & 0.9153 & 0.2230 & 0.3451 & 0.0712 \\
\addlinespace[0.2ex]
\multicolumn{5}{@{}l}{\textit{Including low-$\ell$ EE; $w_0w_a$CDM}} \\
\texttt{Plik} & 0.9842 & 0.3727 & 0.1677 & 0.1107 \\
\texttt{HiLLiPoP} & 0.8987 & 0.3161 & 0.1864 & 0.1459 \\
\texttt{HiLLiK} & 0.9676 & 0.2707 & 0.1141 & 0.0829 \\
\addlinespace[0.2ex]
\multicolumn{5}{@{}l}{\textit{Gaussian $\tau_{0.06}$ prior (no low-$\ell$ EE)}} \\
\texttt{Plik} & 0.6989 & 0.3349 & 0.4911 & {\color{red}0.0067} \\
\texttt{HiLLiPoP} & 0.1287 & 0.1457 & 0.1689 & {\color{red}0.0221} \\
\texttt{HiLLiK} & 0.8930 & 0.1553 & 0.0929 & {\color{red}0.0148} \\
\addlinespace[0.2ex]
\multicolumn{5}{@{}l}{\textit{Gaussian $\tau_{0.09}$ prior (no low-$\ell$ EE)}} \\
\texttt{Plik} & 0.9405 & 0.3486 & 0.9639 & 0.3870 \\
\texttt{HiLLiPoP} & 0.6035 & 0.2045 & 0.3395 & 0.1266 \\
\texttt{HiLLiK} & 0.4422 & 0.2568 & 0.7077 & 0.2331 \\
\addlinespace[0.2ex]
\multicolumn{5}{@{}l}{\textit{Gaussian $\tau_{0.12}$ prior (no low-$\ell$ EE)}} \\
\texttt{Plik} & 0.4924 & 0.2929 & 0.6660 & {\color{red}0.0074} \\
\texttt{HiLLiPoP} & 0.6506 & 0.2657 & 0.2027 & {\color{red}0.0168} \\
\texttt{HiLLiK} & 0.9996 & 0.0540 & 0.3351 & {\color{red}0.0360} \\

\bottomrule
\end{tabular*}
\endgroup
\caption{POT-C $p$-values for CMB-only and CMB+DESI DR2 BAO analyses, with KS derived results shown for comparison. \texttt{Plik} and \texttt{HiLLiPoP} are the Planck PR3 and PR4 high-$\ell$ likelihoods, while \texttt{HiLLiK} combines Planck, ACT, and SPT. Low-$\ell$ \textit{EE} uses \texttt{LoLLiPoP}. The baseline is $\Lambda$CDM including low-$\ell$ \textit{EE} with $A_{\rm lens}=1$. Unless indicated otherwise, analyses use $\Lambda$CDM. Free $A_{\rm lens}$ has a uniform prior; $\tau_{\mu}$ denotes a Gaussian prior with mean $\mu$ and width $0.0086$. Red values have $p<0.05$.}
\label{tab:results_tau_alens_ksp}
\end{table*}

The results of the POT-C test on the LOO--PIT analysis are presented in Table~\ref{tab:results_tau_alens_ksp}. For the CMB-only combinations, we see consistency with uniformity in any configuration, indicating that the CMB measurements are internally consistent within the sensitivity of these diagnostics. The situation changes when DESI DR2 BAO data are included. In the baseline $\Lambda$CDM model with low-$\ell$ \textit{EE} polarization, the POT-C rejects calibration for all three high-$\ell$ likelihoods, with $p$-values between $0.006$ and $0.022$. The KS test, which incorrectly assumes independence between LOO-PIT draws, does not identify a significant discrepancy. Given the deficiencies in the KS test, we do not consider it further. Removing low-$\ell$ \textit{EE} yields acceptable $p$-values in both tests, suggesting that the constraint on the optical depth plays an important role in the joint CMB--BAO inconsistency. Removing these data, however, also broadens the $\tau$ posterior and hence the predictive distributions, which could reduce the power of the test rather than resolve the discrepancy.

To investigate this dependence, we replace low-$\ell$ \textit{EE} with Gaussian priors on $\tau$, centered at $0.06$, $0.09$, and $0.12$, similarly as the process adopted in~\cite{sailer2025, jhaveri2025}. With CMB data alone, all three configurations remain consistent with uniformity. After adding BAO, the response is non-monotonic in $\tau$. The prior centered at $\tau=0.06$, close to the value preferred by low-$\ell$ EE, reproduces the baseline result: the POT-C rejects calibration for all three high-$\ell$ likelihoods. Raising the prior mean to $\tau=0.09$ yields acceptable $p$-values in both tests for all three likelihoods. However, increasing it further to $\tau=0.12$ again leads to significant POT-C rejections for all three likelihoods. The similarity between the $\tau=0.06$ configuration and the baseline analysis suggests that the effect of low-$\ell$ \textit{EE} is primarily associated with its constraint on $\tau$, rather than with other details of the likelihood. The renewed rejection at $\tau=0.12$ indicates that the improvement is not simply a consequence of shifting $\tau$ upwards: predictive calibration is restored only over an intermediate range of optical depths.

\begin{figure*}[t]
    \centering
    \includegraphics[
        width=0.90\textwidth
    ]{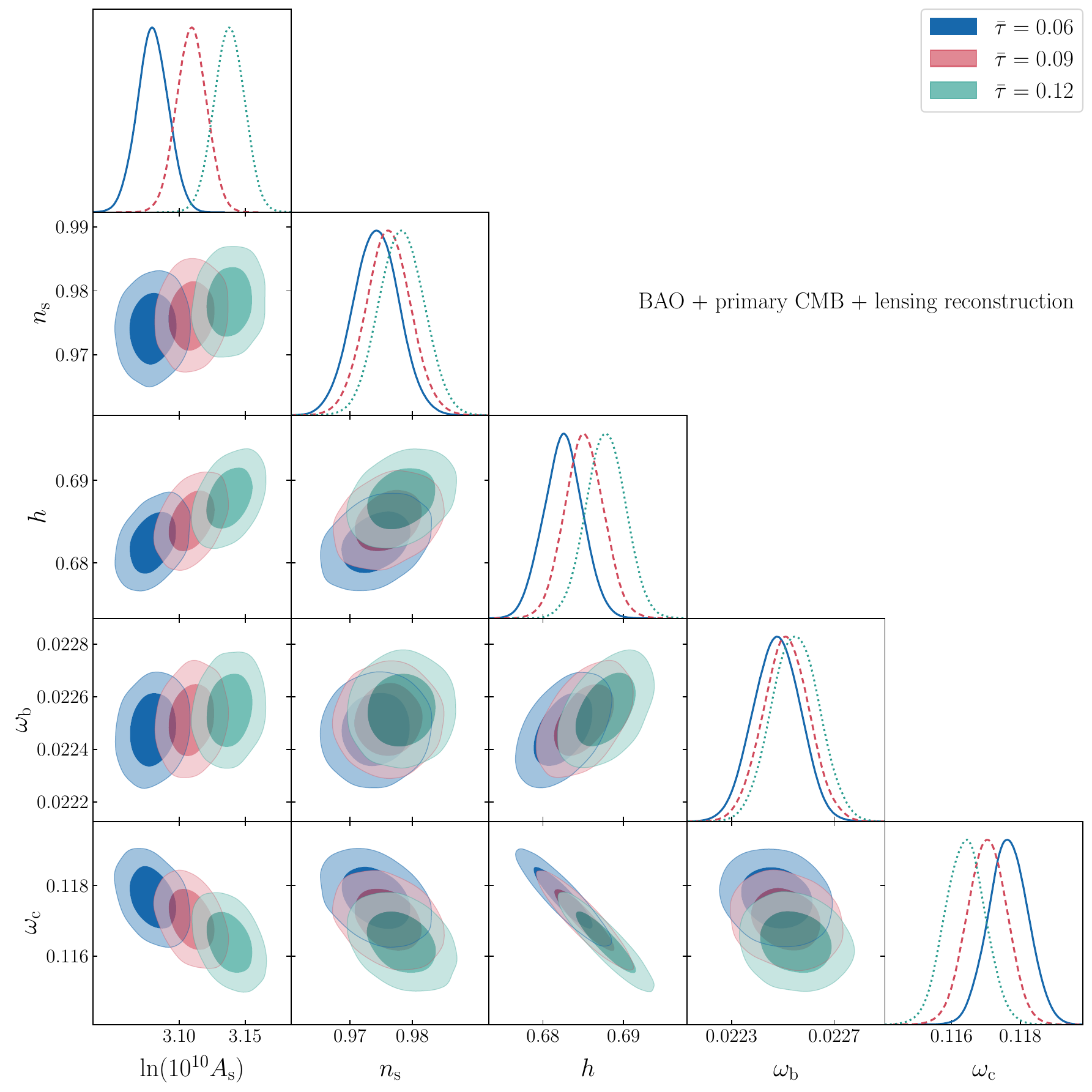}

    \caption{
    Marginalized one- and two-dimensional posterior distributions
    of the cosmological parameters inferred from the combination
    of DESI DR2 BAO, primary CMB anisotropies, and CMB lensing
    reconstruction.
    We compare three Gaussian priors on the reionization optical
    depth, with means $\mu_\tau=0.06$, $0.09$, and $0.12$,
    and common standard deviation $\sigma_\tau=0.0086$.
    All analyses assume the standard lensing amplitude
    $A_{\rm lens}=1$.
    Increasing the assumed optical depth shifts the inferred
    primordial amplitude and propagates into the remaining
    cosmological parameters through their correlations,
    illustrating the sensitivity of cosmological inference
    to the calibration of the primordial fluctuation amplitude.
    }
    \label{fig:tau_triangular}
\end{figure*}

\begin{figure*}[t]
    \centering

    \begin{subfigure}[t]{0.49\textwidth}
        \centering
        \includegraphics[
            width=\linewidth
        ]{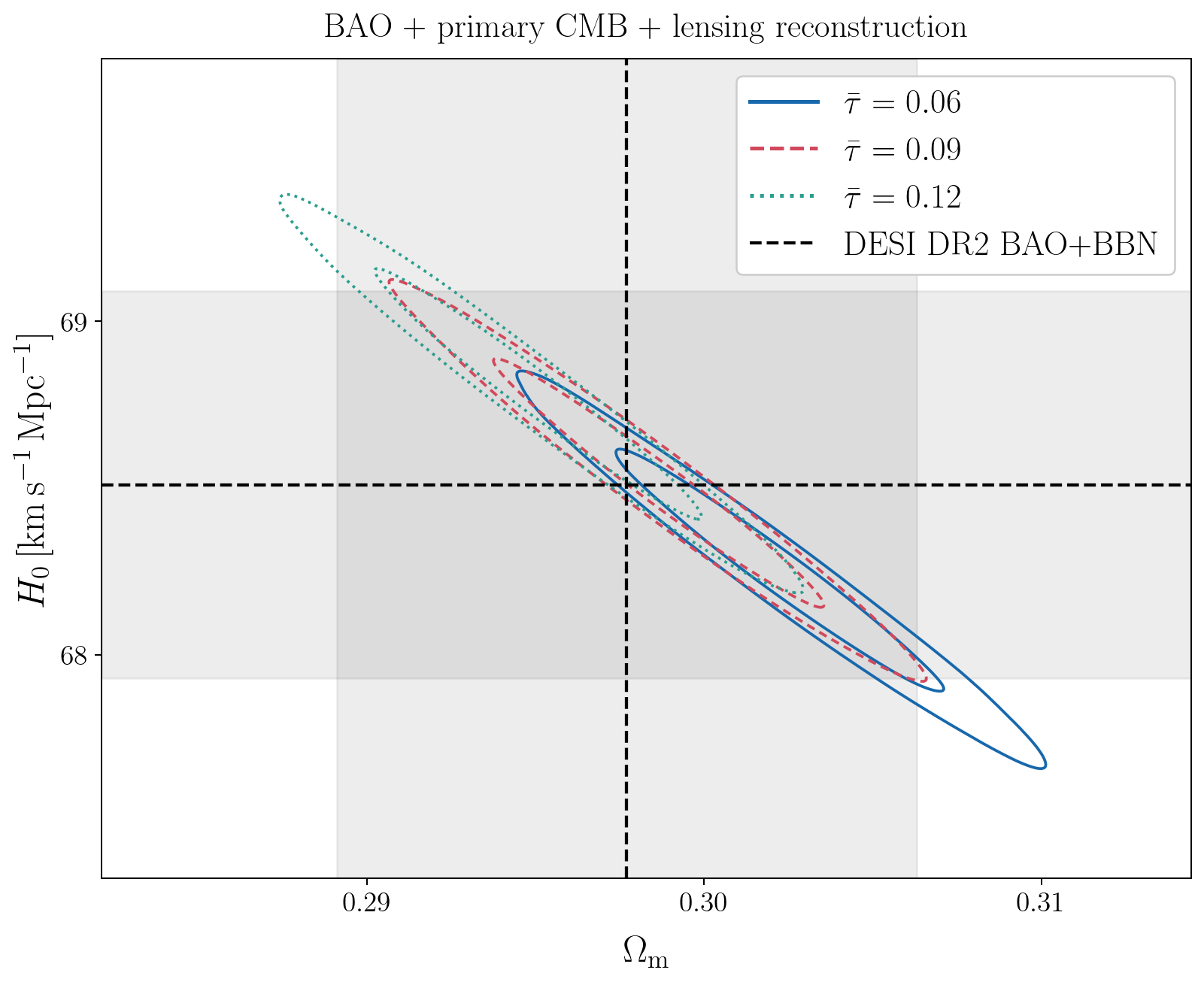}
        \caption{Varying the prior on $\tau$.}
        \label{fig:tau_zoom}
    \end{subfigure}
    \hfill
    \begin{subfigure}[t]{0.49\textwidth}
        \centering
        \includegraphics[
            width=\linewidth
        ]{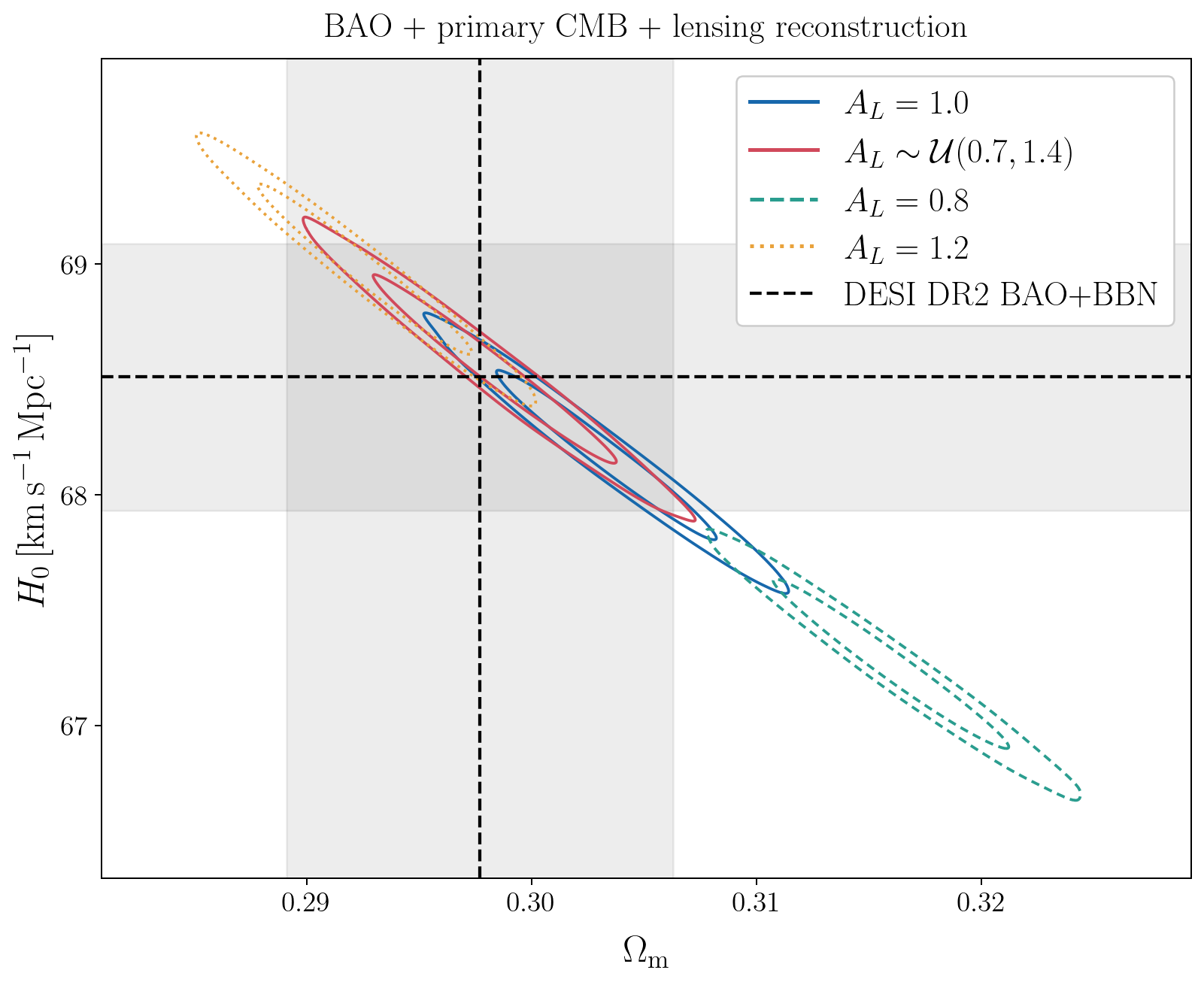}
        \caption{Varying $A_{\rm lens}$.}
        \label{fig:alens_zoom}
    \end{subfigure}

    \caption{
    Marginalized posterior constraints in the
    $(\Omega_{\rm m},H_0)$ plane obtained from the combination
    of DESI DR2 BAO, primary CMB anisotropies, and CMB lensing
    reconstruction.
    The left panel shows the impact of adopting Gaussian priors
    on $\tau$ with means $\mu_\tau=0.06$, $0.09$, and $0.12$
    and fixed width $\sigma_\tau=0.0086$.
    The right panel compares the standard choice
    $A_{\rm lens}=1$ with fixed values
    $A_{\rm lens}=0.8$ and $1.2$, as well as a free
    lensing amplitude with uniform prior
    $\mathcal{U}(0.7,1.4)$.
    The dashed black lines indicate the central values
    inferred from DESI DR2 BAO combined with BBN,
    while the grey bands represent their marginalized
    uncertainties.
    Increasing $\tau$ or adopting a larger lensing amplitude
    shifts the inferred matter density and Hubble constant
    towards the DESI BAO+BBN reference constraints.
    These results illustrate how assumptions about
    reionization and lensing-induced smoothing can affect
    the apparent agreement between CMB and late-time
    cosmological measurements.
    }
    \label{fig:tau_alens_zoom}
\end{figure*}

The corresponding shifts in cosmological parameters are shown in Fig.~\ref{fig:tau_triangular}, with the $(\Omega_m,H_0)$ constraints highlighted in Fig.~\ref{fig:tau_zoom}. High-$\ell$ CMB measurements constrain approximately the combination $A_{\rm s}e^{-2\tau}$, so a higher $\tau$ requires a larger primordial amplitude $A_{\rm s}$. At fixed background cosmology, this raises $\sigma_8$ and hence the predicted lensing signal. The lensing amplitude, however, is tightly constrained both by the reconstruction and by the smoothing of the acoustic peaks. The fit therefore compensates by lowering $\omega_{\rm c}$, which reduces the lensing power through its dependence on the matter density. Because the CMB tightly fixes the acoustic angular scale, this in turn moves the posterior along the $\Omega_m$--$H_0$ degeneracy towards lower $\Omega_m$ and higher $H_0$. As a result, the inferred parameters move steadily closer to the DESI BAO+BBN reference constraints as the prior mean on $\tau$ increases. The predictive calibration does not follow the same monotonic trend, however (Table~\ref{tab:results_tau_alens_ksp}): closer agreement in the $(\Omega_m,H_0)$ plane is not by itself sufficient for the joint CMB+BAO description to be posterior predictively calibrated. The preference for elevated optical depths is consistent with recent analyses that exclude low-$\ell$ EE~\cite{sailer2025,jhaveri2025}. We emphasize, however, that these configurations should be regarded as diagnostic tests of the role of $\tau$ rather than as a physically preferred reionization scenario, particularly for $\tau=0.12$, which is in tension with existing constraints on reionization.

\begin{figure*}[t]
    \centering
    \includegraphics[
        width=0.90\textwidth
    ]{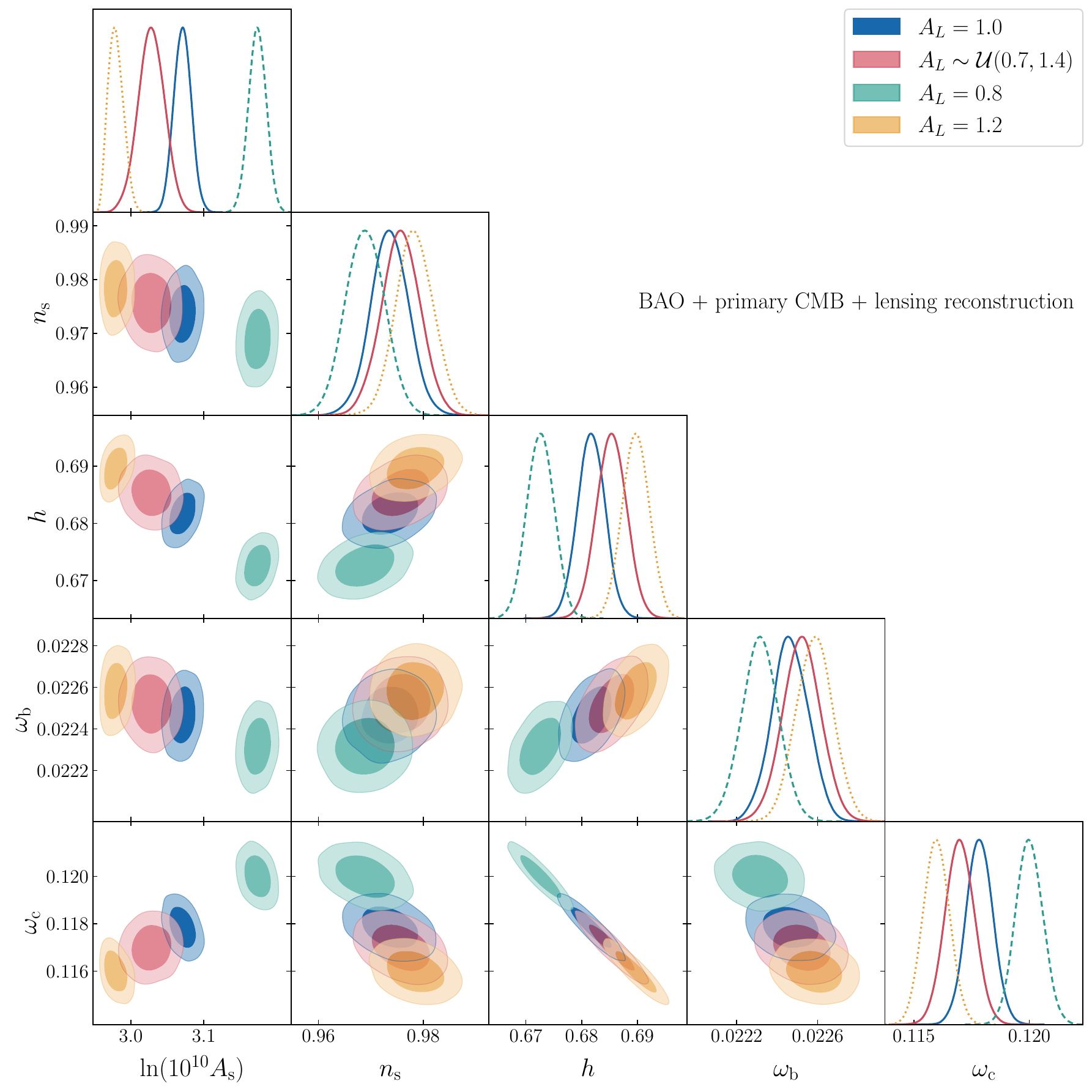}

    \caption{
    Marginalized one- and two-dimensional posterior distributions
    of the cosmological parameters inferred from DESI DR2 BAO,
    primary CMB anisotropies, and CMB lensing reconstruction.
    We compare the standard $\Lambda$CDM assumption
    $A_{\rm lens}=1$ with two fixed values,
    $A_{\rm lens}=0.8$ and $A_{\rm lens}=1.2$,
    and an extended analysis in which $A_{\rm lens}$ is
    allowed to vary with a uniform prior
    $A_{\rm lens}\sim\mathcal{U}(0.7,1.4)$.
    The different assumptions produce appreciable shifts
    in the inferred cosmological parameters, particularly
    in the primordial amplitude and the matter density.
    These variations illustrate the interplay between
    lensing-induced smoothing of the CMB acoustic peaks
    and the determination of the background cosmology.
    }
    \label{fig:alens_triangular}
\end{figure*}

A related behaviour emerges when varying the phenomenological lensing amplitude $A_{\rm lens}$. For CMB+BAO, fixing $A_{\rm lens}=1.2$ or allowing it to vary freely yields acceptable $p$-values in both tests for all three high-$\ell$ likelihoods, although for \texttt{HiLLiPoP} with $A_{\rm lens}=1.2$ the POT-C $p$-value lies close to the significance threshold. Fixing $A_{\rm lens}=0.8$ instead leads to rejections by both tests for all three likelihoods, the only configuration in which the KS test also detects a significant departure. The associated parameter degeneracies are illustrated in Fig.~\ref{fig:alens_triangular}. With $A_{\rm lens}=1$, the smoothing of the acoustic peaks preferred by the high-$\ell$ spectra must be produced by physical lensing, favouring larger values of $A_{\rm s}$ and $\omega_{\rm c}$. A larger $A_{\rm lens}$ supplies this smoothing without a corresponding increase in the physical lensing power, so the preferred values of $A_{\rm s}$ and $\omega_{\rm c}$ decrease, accompanied by shifts towards lower $\Omega_m$ and higher $H_0$. Fixing $A_{\rm lens}=0.8$ has the opposite effect. As shown in Fig.~\ref{fig:alens_zoom}, increasing $A_{\rm lens}$ brings the posterior closer to the DESI BAO+BBN reference region. Unlike the free-$A_{\rm lens}$ case, which adds a degree of freedom and therefore broadens the predictive distributions, the fixed value $A_{\rm lens}=1.2$ restores calibration without additional freedom, indicating that the improvement reflects the shift in the lensing amplitude rather than a loss of statistical power.

The similarity of shifts in the $(\Omega_m,H_0)$ plane obtained by increasing $\tau$ or $A_{\rm lens}$ follow from their common effect on the lensing-induced smoothing of the acoustic peaks. On scales well inside the horizon at reionization, the primary CMB spectra constrain approximately the combination $A_{\rm s}e^{-2\tau}$, while the lensing-potential power is proportional to $A_{\rm s}$:
\begin{equation}
\mathcal{A}_{\rm prim}\equiv A_{\rm s}e^{-2\tau}\simeq \mathrm{const},
\qquad
C_L^{\phi\phi}\propto A_{\rm s}F_L(\omega_m,H_0,\ldots),
\label{eq:As_tau_lensing}
\end{equation}
where $F_L$ encodes the dependence on the matter transfer function, growth history, and lensing geometry~\cite{Planck:2016tof,Pan:2014xua}. A change in $\tau$ can therefore be compensated by $\mathrm{d}\ln A_{\rm s}=2\,\mathrm{d}\tau$, which leaves the unlensed spectra approximately unchanged but rescales the lensing power by $e^{2\tau}$. The response of the lensed spectra along this amplitude-preserving direction is
\begin{equation}
    g_\tau^{XY}(\ell)
    \equiv
    \left.
    \frac{\mathrm{d}C_\ell^{XY}}{\mathrm{d}\tau}
    \right|_{\mathcal{A}_{\rm prim}}
    =
    \frac{\partial C_\ell^{XY}}{\partial\tau}
    +2\frac{\partial C_\ell^{XY}}{\partial\ln A_{\rm s}},
    \qquad XY\in\{TT,TE,EE\},
    \label{eq:compensated_tau_response}
\end{equation}
with the remaining cosmological parameters held fixed. Since $A_{\rm lens}$ rescales the same lensing power, $g_\tau^{XY}$ should closely resemble $\partial C_\ell^{XY}/\partial A_{\rm lens}$, with a coefficient close to 2.

\begin{figure*}[t]
    \centering
    \includegraphics[width=0.90\textwidth]{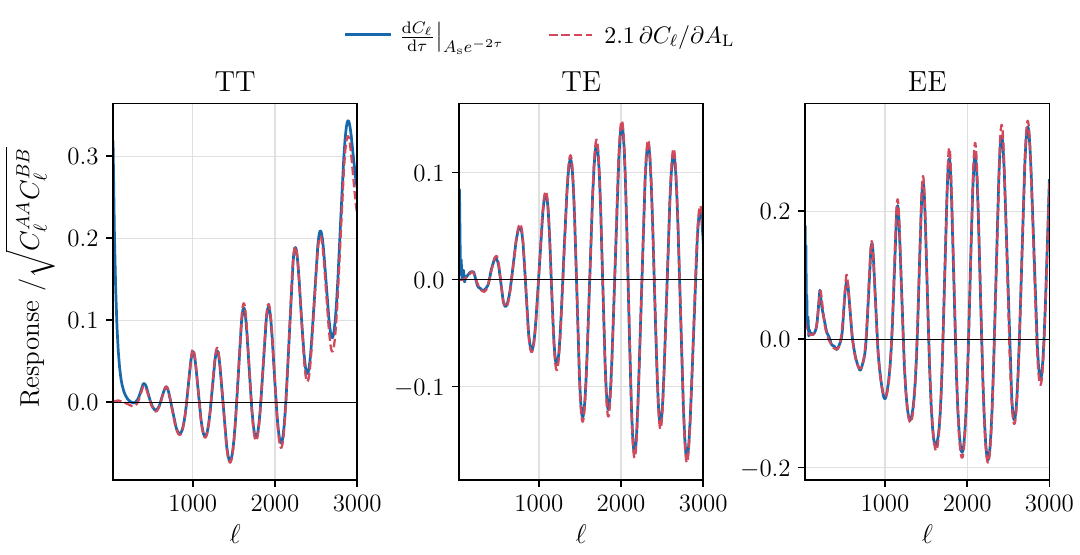}
    \caption{
Spectral responses underlying the $\tau$--$A_{\rm lens}$ degeneracy in the primary CMB. Solid blue: $g_\tau \equiv \left.\mathrm{d}C_\ell/\mathrm{d}\tau\right|_{A_{\rm s}e^{-2\tau}}$, the response to varying the optical depth while adjusting $A_{\rm s}$ to preserve the primary amplitude $A_{\rm s}e^{-2\tau}$. Dashed red: $2.1\,\partial C_\ell/\partial A_{\rm lens}$, with the same coefficient for all three spectra. Responses are divided by $C_\ell^{TT}$ and $C_\ell^{EE}$ in the corresponding panels, and by $\sqrt{C_\ell^{TT}C_\ell^{EE}}$ for $TE$ to avoid the zero crossings of the cross-spectrum. All derivatives are evaluated at a \textit{Planck} 2018 fiducial $\Lambda$CDM cosmology with $A_{\rm lens}=1$.
}
    \label{fig:tau_alens_degeneracy}
\end{figure*}

Figure~\ref{fig:tau_alens_degeneracy} confirms this expectation.\footnote{
The derivatives were computed using automatic differentiation with \texttt{ForwardDiff.jl} through the \texttt{Capse.jl} emulators. We independently checked the Jacobian using \texttt{FiniteDiff.jl} applied to native \texttt{CAMB} predictions, testing three finite-difference step sizes. Over $30\leq\ell\leq3000$, the individual derivatives agree to better than $0.3\%$ in the joint Gaussian covariance-weighted norm.}
A single joint covariance-weighted fit to the three spectra gives $g_\tau^{XY}\simeq 2.1\,\partial C_\ell^{XY}/\partial A_{\rm lens}$, so that, to first order,
\begin{equation}
    \delta C_\ell^{XY}
    \simeq
    \frac{\partial C_\ell^{XY}}{\partial A_{\rm lens}}
    \left(\delta A_{\rm lens}+2.1\,\delta\tau\right).
    \label{eq:tau_alens_degeneracy}
\end{equation}
Increasing $A_{\rm lens}$ from unity to $1.1$ is thus approximately equivalent, in terms of smoothing, to increasing the optical depth by $\Delta\tau\simeq0.048$. This is a local spectral degeneracy rather than an exact symmetry: the low-multipole reionization signal, the detailed scale dependence of lensing, and the remaining data and parameter constraints prevent an exact compensation.

Although the two modifications produce the same smoothing, they differ in their physical content. At fixed background cosmology and matter power-spectrum shape, $C_L^{\phi\phi}\propto\sigma_8^2\propto A_{\rm s}$, so increasing $\tau$ by $\Delta\tau\simeq0.048$ at fixed $\mathcal{A}_{\rm prim}$ raises $\sigma_8$ by a factor $e^{\Delta\tau}\simeq1.05$, i.e.\ $10\%$ more physical lensing power. Increasing $A_{\rm lens}$ instead enhances the smoothing without stronger matter clustering, and for a fixed observed smoothing it allows a \emph{lower} $\sigma_8$. The two modifications can therefore produce similar shifts in $(\Omega_m,H_0)$ while implying different amplitudes of matter fluctuations.


Finally, we consider the $w_0w_a$CDM extension, with results shown in Table~\ref{tab:results_tau_alens_ksp}. Allowing the dark energy equation of state to evolve removes the significant departures from uniformity found in the baseline model, with acceptable $p$-values for both diagnostics and all three high-$\ell$ likelihoods. This indicates that additional freedom in the expansion history can also accommodate the differences between CMB and BAO constraints, without requiring changes to the assumed optical depth or lensing amplitude.

The qualitative picture is stable across the three high-$\ell$ likelihoods. In every configuration considered, \texttt{Plik}, \texttt{HiLLiPoP}, and \texttt{HiLLiK} lead to the same conclusion in both tests: either all three are consistent with calibration or all three are rejected. The discrepancy is therefore robust to the differences in data processing between \textit{Planck} PR3 and PR4, to the associated changes in sky masks and foreground modelling, and to the inclusion of ACT and SPT data in \texttt{HiLLiK}. Since all three likelihoods share the \textit{Planck} sky, however, this agreement tests the robustness of the analysis choices rather than providing fully independent confirmation.


Overall, our results indicate that the CMB measurements do not exhibit significant internal predictive inconsistencies, while their combination with DESI BAO exposes a sensitivity to the assumed cosmological model. This discrepancy can be alleviated by increasing the optical depth, modifying the phenomenological lensing amplitude, or allowing an evolving dark energy equation of state, although these alternatives differ in their ability to restore predictive calibration. 


\section{Conclusions}
\label{sec:conclusions}

The combination of CMB measurements with DESI DR2 BAO provides a stringent test of the consistency of the standard cosmological model. In this work, we have applied LOO--PIT to several CMB and CMB+BAO combinations, investigating their posterior predictive calibration under different assumptions about the optical depth to reionization, $\tau$, the phenomenological lensing amplitude, $A_{\rm lens}$, and the dark energy equation of state. We considered three high-$\ell$ likelihoods, \texttt{Plik}, \texttt{HiLLiPoP}, and \texttt{HiLLiK}, and quantified departures from calibration using the POT-C test.

Our main result is that the CMB-only combinations show no significant departures from posterior predictive calibration, regardless of the high-$\ell$ likelihood considered. However, adding DESI DR2 BAO to the baseline $\Lambda$CDM analysis, including low-$\ell$ \textit{EE} polarization, leads to a significant rejection by the POT-C for all three high-$\ell$ likelihoods, with $p$-values between $0.006$ and $0.022$. Removing low-$\ell$ \textit{EE} yields acceptable $p$-values, suggesting that the determination of $\tau$ plays an important role in the apparent inconsistency between CMB and BAO measurements. Since removing low-$\ell$ \textit{EE} also broadens the $\tau$ posterior, and hence the predictive distributions, we tested this interpretation with fixed-width priors on $\tau$, as described below.

We investigated this dependence by replacing low-$\ell$ \textit{EE} with Gaussian priors on $\tau$ centered at $0.06$, $0.09$, and $0.12$. A prior centered at $\tau=0.06$, close to the low-$\ell$ \textit{EE} value, reproduces the baseline rejection, indicating that the discrepancy is closely tied to the low optical depth preferred by large-scale CMB polarization rather than to other aspects of that likelihood. A prior centered at $\tau=0.09$ restores acceptable calibration in both tests for all three high-$\ell$ likelihoods, even when BAO data are included. The response is not monotonic, however: at $\tau=0.12$ the POT-C again rejects calibration, even though the inferred $(\Omega_m,H_0)$ lie closer to the DESI BAO+BBN constraints. Predictive calibration is therefore restored only over an intermediate range of optical depths, and agreement in parameter space alone is not a sufficient criterion for consistency. These findings are qualitatively consistent with recent studies of the physical consistency of analyses that exclude low-$\ell$ \textit{EE} measurements~\cite{sailer2025,jhaveri2025}. We nevertheless regard these configurations as diagnostic tests of the role of $\tau$, rather than as evidence for a particular reionization history.

Increasing $A_{\rm lens}$ to $1.2$, or allowing it to vary freely, likewise restores acceptable calibration in both tests for all three high-$\ell$ likelihoods, while fixing $A_{\rm lens}=0.8$ leads to rejections by both. Both modifications shift the inferred matter density and Hubble constant towards the DESI BAO+BBN reference constraints. The similarity between the effects of $\tau$ and $A_{\rm lens}$ follows from their common influence on the lensing-induced smoothing of the acoustic peaks: at fixed primary CMB amplitude, the smoothing scales approximately as $A_{\rm lens}e^{2\tau}$, so that increasing $A_{\rm lens}$ from unity to $1.1$ is comparable to increasing $\tau$ by $\Delta\tau\simeq0.048$ (Fig.~\ref{fig:tau_alens_degeneracy}). The two modifications nevertheless differ in their physical content. Increasing $\tau$ produces the additional smoothing by raising $A_{\rm s}$, and hence $\sigma_8$ and the physical lensing power, whereas increasing $A_{\rm lens}$ supplies it without stronger matter clustering. This difference may explain why calibration degrades again at $\tau=0.12$ but not at large $A_{\rm lens}$: the higher $\sigma_8$ implied by a large optical depth must be reconciled with the lensing reconstruction, which constrains approximately $\sigma_8\Omega_m^{0.25}$~\cite{Planck:2015mym}, whereas a phenomenological increase in $A_{\rm lens}$ carries no such cost. 

We also considered the $w_0w_a$CDM extension, allowing the dark energy equation of state to evolve with redshift. In this case, both statistical tests yield acceptable $p$-values for all three high-$\ell$ likelihoods, indicating that the additional freedom in the expansion history can accommodate the CMB+BAO measurements without significant departures from posterior predictive calibration. This result is complementary to the recent analysis of Ref.~\cite{Karim:2026jcx}, which used leave-one-redshift-block-out predictive scoring to compare $\Lambda$CDM and $w_0w_a$CDM. Their analysis found that the modest predictive preference for evolving dark energy is primarily driven by the DESI LRG2 measurements at $z=0.706$, rather than by supernova data. While their approach evaluates the relative predictive performance of competing models, our analysis tests their absolute posterior predictive calibration. Together, these approaches demonstrate how predictive diagnostics can provide information beyond conventional parameter-space comparisons and global goodness-of-fit statistics.

An important methodological result is the substantial difference between the KS and POT-C diagnostics. Although the KS test provides a natural baseline for testing uniformity, it fails to detect the departures identified by the POT-C in several of our CMB+BAO configurations. This is consistent with the findings of Ref.~\cite{tesso2026}, which demonstrated the limitations of standard KS-based tests for correlated LOO--PIT values. More generally, the construction and interpretation of posterior predictive tests for correlated cosmological data are not straightforward. The recent DES Year 6 analysis~\cite{DES:2026bft} highlights the importance of validating these diagnostics, showing that nuisance-parameter degeneracies can conceal genuine inconsistencies, while projection effects can produce apparent discrepancies even for statistically consistent data. These findings emphasize the need for tests with well-characterized statistical properties, including their calibration and sensitivity to relevant departures from the null hypothesis. Our results provide a concrete example: relying on the KS test alone would miss the significant calibration failures identified by the POT-C.

We emphasize that our results do not establish a unique origin for the observed discrepancy. As is standard for posterior predictive tests, the LOO--PIT null hypothesis concerns the joint predictive description provided by the cosmological model, likelihoods, covariance matrices, and adopted data combinations. Its rejection does not, by itself, distinguish between an inadequate cosmological model, residual observational systematics, or likelihood misspecification. Nevertheless, the diagnostic identifies the assumptions under which the discrepancy appears and the extensions that can alleviate it.

Future work should extend this analysis to models with varying neutrino masses and other modifications of the cosmological framework, as well as investigate the impact of different CMB likelihood implementations, multipole ranges, and independent lensing reconstruction measurements. Applying complementary predictive scoring and posterior predictive diagnostics to the same datasets would also help identify which measurements drive the apparent inconsistencies and whether alternative models genuinely improve their predictive description. More generally, our findings demonstrate the value of sensitive, carefully validated posterior predictive diagnostics as a complement to conventional parameter-space comparisons in precision cosmology.

\acknowledgments
MB and WP acknowledge the support of the Government of Canada's New Frontiers in Research Fund (NFRF), [NFRFE-2025-00329]. WP acknowledges the support of the Natural Sciences and Engineering Research Council of Canada (NSERC), [RGPIN-2025-03931] and from the Canadian Space Agency. ES acknowledges support from a NSERC graduate fellowship. Research at Perimeter Institute is supported in part by the Government of Canada through the Department of Innovation, Science and Economic Development Canada and by the Province of Ontario through the Ministry of Colleges and Universities.
This research was enabled in part by support provided by Compute Ontario (computeontario.ca) and the Digital Research Alliance of Canada (alliancecan.ca).

This research used data obtained with the Dark Energy Spectroscopic Instrument (DESI). DESI construction and operations is managed by the Lawrence Berkeley National Laboratory. This material is based upon work supported by the U.S. Department of Energy, Office of Science, Office of High-Energy Physics, under Contract No. DE–AC02–05CH11231, and by the National Energy Research Scientific Computing Center, a DOE Office of Science User Facility under the same contract. Additional support for DESI was provided by the U.S. National Science Foundation (NSF), Division of Astronomical Sciences under Contract No. AST-0950945 to the NSF’s National Optical-Infrared Astronomy Research Laboratory; the Science and Technology Facilities Council of the United Kingdom; the Gordon and Betty Moore Foundation; the Heising-Simons Foundation; the French Alternative Energies and Atomic Energy Commission (CEA); the National Council of Humanities, Science and Technology of Mexico (CONAHCYT); the Ministry of Science and Innovation of Spain (MICINN), and by the DESI Member Institutions: \url{https://www.desi.lbl.gov/collaborating-institutions}. The DESI collaboration is honored to be permitted to conduct scientific research on I’oligam Du’ag (Kitt Peak), a mountain with particular significance to the Tohono O’odham Nation. Any opinions, findings, and conclusions or recommendations expressed in this material are those of the author(s) and do not necessarily reflect the views of the U.S. National Science Foundation, the U.S. Department of Energy, or any of the listed funding agencies.









\bibliographystyle{JHEP}
\bibliography{biblio}

@article{sailer2025,
    author = "Sailer, Noah and Farren, Gerrit S. and Ferraro, Simone and White, Martin",
    title = "{Dispu$\tau$able: the high cost of a low optical depth}",
    eprint = "2504.16932",
    archivePrefix = "arXiv",
    primaryClass = "astro-ph.CO",
    year = "2025"
}

@article{nguyen2024,
    author = "Nguyen, Alan B. H. and Bonici, Marco and McGee, Glen and Percival, Will J.",
    title = "{LOO-PIT: A sensitive posterior test}",
    eprint = "2410.03507",
    archivePrefix = "arXiv",
    primaryClass = "astro-ph.CO",
    doi = "10.1088/1475-7516/2025/01/008",
    journal = "JCAP",
    volume = "01",
    pages = "008",
    year = "2025"
}

@article{jhaveri2025,
    author = "Jhaveri, Tanisha and Karwal, Tanvi and Hu, Wayne",
    title = "{Turning a negative neutrino mass into a positive optical depth}",
    eprint = "2504.21813",
    archivePrefix = "arXiv",
    primaryClass = "astro-ph.CO",
    year = "2025"
}

@article{burkner2020,
    author = "B{\"u}rkner, Paul-Christian and Gabry, Jonah and Vehtari, Aki",
    title = "{Efficient leave-one-out cross-validation for Bayesian non-factorized normal and Student-t models}",
    eprint = "1810.10559",
    archivePrefix = "arXiv",
    primaryClass = "stat.ME",
    year = "2020"
}

@article{planck2018likelihoods,
    author = "{Planck Collaboration}",
    title = "{Planck 2018 results. V. CMB power spectra and likelihoods}",
    eprint = "1907.12875",
    archivePrefix = "arXiv",
    primaryClass = "astro-ph.CO",
    year = "2020"
}

@article{sundararajan2001,
    author       = "Sundararajan, S. and Keerthi, S. S.",
    title        = "{Predictive Approaches for Choosing Hyperparameters in Gaussian Processes}",
    journal      = "Neural Computation",
    volume       = "13",
    number       = "5",
    pages        = "1103--1118",
    year         = "2001",
    month        = "May",
    issn         = "0899-7667",
    doi          = "10.1162/08997660151134343",
    url          = "https://doi.org/10.1162/08997660151134343",
    eprint       = "https://direct.mit.edu/neco/article-pdf/13/5/1103/814822/08997660151134343.pdf"
}

@article{vehtari2015,
    author       = "Vehtari, Aki and Simpson, Daniel and Gelman, Andrew and Yao, Yuling and Gabry, Jonah",
    title        = "{Pareto Smoothed Importance Sampling}",
    journal      = "J. Mach. Learn. Res.",
    volume       = "25",
    number       = "72",
    pages        = "1--58",
    eprint       = "1507.02646",
    archivePrefix= "arXiv",
    primaryClass = "stat.CO",
    year         = "2024"
}

@Article{vehtari2017, 
  author = "Aki Vehtari and Andrew Gelman and Jonah Gabry",
  title = "{Practical Bayesian model evaluation using leave-one-out cross-validation and WAIC}",
  year = {2017},
  journal = {Statistics and Computing},
  volume = {27},
  issue = {5},
  pages = {1413--1432},
  doi = {10.1007/s11222-016-9696-4},
}

@article{zhang2009,
    author       = "Zhang, Jin and Stephens, Michael A.",
    title        = "{A New and Efficient Estimation Method for the Generalized Pareto Distribution}",
    journal      = "Technometrics",
    volume       = "51",
    number       = "3",
    pages        = "316--325",
    year         = "2009",
    issn         = "0040-1706, 1537-2723",
    url          = "http://www.jstor.org/stable/40586625",
    note         = "Accessed: 2024-03-11"
}

@article{aghanim2020,
  author       = {N. Aghanim et al. (Planck Collaboration)},
  title        = {Planck 2018 results. VI. Cosmological parameters},
  journal      = {Astronomy \& Astrophysics},
  volume       = {641},
  pages        = {A6},
  year         = {2020},
  doi          = {10.1051/0004-6361/201833910},
  eprint       = {1807.06209},
  archivePrefix= {arXiv},
  primaryClass = {astro-ph.CO}
}

@article{desi2025,
  author       = {M. Abdul Karim et al. (DESI Collaboration)},
  title        = "{DESI DR2 Results II: Measurements of Baryon Acoustic Oscillations and Cosmological Constraints}",
  journal      = {arXiv e-prints},
  eprint       = {2503.14738},
  archivePrefix= {arXiv},
  primaryClass = {astro-ph.CO},
  year         = {2025}
}

@article{Green:2024xbb,
    author = "Green, Daniel and Meyers, Joel",
    title = "{Cosmological preference for a negative neutrino mass}",
    eprint = "2407.07878",
    archivePrefix = "arXiv",
    primaryClass = "astro-ph.CO",
    doi = "10.1103/PhysRevD.111.083507",
    journal = "Phys. Rev. D",
    volume = "111",
    number = "8",
    pages = "083507",
    year = "2025"
}

@article{DESI:2025fxa,
    author = "Abdul Karim, M. and others",
    collaboration = "DESI",
    title = "{Data Release 1 of the Dark Energy Spectroscopic Instrument}",
    eprint = "2503.14745",
    archivePrefix = "arXiv",
    primaryClass = "astro-ph.CO",
    reportNumber = "FERMILAB-PUB-25-0163-PPD",
    month = "3",
    year = "2025"
}

@article{Wright:2024qvd,
    author = "Wright, Angus H. and others",
    title = "{The fifth data release of the Kilo Degree Survey: Multi-epoch optical/NIR imaging covering wide and legacy-calibration fields}",
    eprint = "2503.19439",
    archivePrefix = "arXiv",
    primaryClass = "astro-ph.GA",
    doi = "10.1051/0004-6361/202346730",
    journal = "Astron. Astrophys.",
    volume = "686",
    pages = "A170",
    year = "2024"
}

@article{DES:2005dhi,
    author = "Abbott, T. and others",
    collaboration = "DES",
    title = "{The Dark Energy Survey}",
    eprint = "astro-ph/0510346",
    archivePrefix = "arXiv",
    reportNumber = "FERMILAB-PUB-05-656-A",
    month = "10",
    year = "2005"
}

@ARTICLE{2013ApJS..208...19H,
       author = {{Hinshaw}, G. and {Larson}, D. and {Komatsu}, E. and {Spergel}, D.~N. and {Bennett}, C.~L. and {Dunkley}, J. and {Nolta}, M.~R. and {Halpern}, M. and {Hill}, R.~S. and {Odegard}, N. and {Page}, L. and {Smith}, K.~M. and {Weiland}, J.~L. and {Gold}, B. and {Jarosik}, N. and {Kogut}, A. and {Limon}, M. and {Meyer}, S.~S. and {Tucker}, G.~S. and {Wollack}, E. and {Wright}, E.~L.},
        title = "{Nine-year Wilkinson Microwave Anisotropy Probe (WMAP) Observations: Cosmological Parameter Results}",
      journal = {\apjs},
         year = 2013,
        month = oct,
       volume = {208},
       number = {2},
          eid = {19},
        pages = {19},
          doi = {10.1088/0067-0049/208/2/19},
archivePrefix = {arXiv},
       eprint = {1212.5226},
 primaryClass = {astro-ph.CO},
       adsurl = {https://ui.adsabs.harvard.edu/abs/2013ApJS..208...19H}
}

@article{BOSS:2015ewx,
    author = "Reid, Beth and others",
    collaboration = "BOSS",
    title = "{SDSS-III Baryon Oscillation Spectroscopic Survey Data Release 12: galaxy target selection and large scale structure catalogues}",
    eprint = "1509.06529",
    archivePrefix = "arXiv",
    primaryClass = "astro-ph.CO",
    doi = "10.1093/mnras/stv2382",
    journal = "Mon. Not. Roy. Astron. Soc.",
    volume = "455",
    number = "2",
    pages = "1553--1573",
    year = "2016"
}

@article{Brout:2022vxf,
    author = "Brout, Dillon and others",
    title = "{The Pantheon+ Analysis: Cosmological Constraints}",
    eprint = "2202.04077",
    archivePrefix = "arXiv",
    primaryClass = "astro-ph.CO",
    doi = "10.3847/1538-4357/ac8e04",
    journal = "Astrophys. J.",
    volume = "938",
    number = "2",
    pages = "110",
    year = "2022"
}

@article{DES:2024jxu,
    author = "Abbott, T. M. C. and others",
    collaboration = "DES",
    title = "{The Dark Energy Survey: Cosmology Results with {\ensuremath{\sim}}1500 New High-redshift Type Ia Supernovae Using the Full 5 yr Data Set}",
    eprint = "2401.02929",
    archivePrefix = "arXiv",
    primaryClass = "astro-ph.CO",
    reportNumber = "FERMILAB-PUB-23-0821-PPD, DES-2023-805",
    doi = "10.3847/2041-8213/ad6f9f",
    journal = "Astrophys. J. Lett.",
    volume = "973",
    number = "1",
    pages = "L14",
    year = "2024"
}

@article{Elbers:2025vlz,
    author = "Elbers, W. and others",
    title = "{Constraints on neutrino physics from DESI DR2 BAO and DR1 full shape}",
    eprint = "2503.14744",
    archivePrefix = "arXiv",
    primaryClass = "astro-ph.CO",
    reportNumber = "FERMILAB-PUB-25-0168-PPD",
    doi = "10.1103/w9pk-xsk7",
    journal = "Phys. Rev. D",
    volume = "112",
    number = "8",
    pages = "083513",
    year = "2025"
}

@article{KiDS:2020suj,
    author = "Asgari, Marika and others",
    collaboration = "KiDS",
    title = "{KiDS-1000 Cosmology: Cosmic shear constraints and comparison between two point statistics}",
    eprint = "2007.15633",
    archivePrefix = "arXiv",
    primaryClass = "astro-ph.CO",
    doi = "10.1051/0004-6361/202039070",
    journal = "Astron. Astrophys.",
    volume = "645",
    pages = "A104",
    year = "2021"
}

@article{DESI:2024mwx,
    author = "Adame, A. G. and others",
    collaboration = "DESI",
    title = "{DESI 2024 VI: cosmological constraints from the measurements of baryon acoustic oscillations}",
    eprint = "2404.03002",
    archivePrefix = "arXiv",
    primaryClass = "astro-ph.CO",
    reportNumber = "FERMILAB-PUB-24-0154-PPD",
    doi = "10.1088/1475-7516/2025/02/021",
    journal = "JCAP",
    volume = "02",
    pages = "021",
    year = "2025"
}

@article{DESI:2024hhd,
    author = "Adame, A. G. and others",
    collaboration = "DESI",
    title = "{DESI 2024 VII: cosmological constraints from the full-shape modeling of clustering measurements}",
    eprint = "2411.12022",
    archivePrefix = "arXiv",
    primaryClass = "astro-ph.CO",
    reportNumber = "FERMILAB-PUB-24-0854-PPD",
    doi = "10.1088/1475-7516/2025/07/028",
    journal = "JCAP",
    volume = "07",
    pages = "028",
    year = "2025"
}

@article{Verde:2023lmm,
    author = {Verde, Licia and Sch{\"o}neberg, Nils and Gil-Mar{\'\i}n, H{\'e}ctor},
    title = "{A Tale of Many H0}",
    eprint = "2311.13305",
    archivePrefix = "arXiv",
    primaryClass = "astro-ph.CO",
    doi = "10.1146/annurev-astro-052622-033813",
    journal = "Ann. Rev. Astron. Astrophys.",
    volume = "62",
    number = "1",
    pages = "287--331",
    year = "2024"
}

@article{Planck:2015fie,
    author = "Ade, P. A. R. and others",
    collaboration = "Planck",
    title = "{Planck 2015 results. XIII. Cosmological parameters}",
    eprint = "1502.01589",
    archivePrefix = "arXiv",
    primaryClass = "astro-ph.CO",
    doi = "10.1051/0004-6361/201525830",
    journal = "Astron. Astrophys.",
    volume = "594",
    pages = "A13",
    year = "2016"
}

@article{Chevallier:2000qy,
    author = "Chevallier, Michel and Polarski, David",
    title = "{Accelerating universes with scaling dark matter}",
    eprint = "gr-qc/0009008",
    archivePrefix = "arXiv",
    doi = "10.1142/S0218271801000822",
    journal = "Int. J. Mod. Phys. D",
    volume = "10",
    pages = "213--224",
    year = "2001"
}

@article{Linder:2002et,
    author = "Linder, Eric V.",
    title = "{Exploring the expansion history of the universe}",
    eprint = "astro-ph/0208512",
    archivePrefix = "arXiv",
    doi = "10.1103/PhysRevLett.90.091301",
    journal = "Phys. Rev. Lett.",
    volume = "90",
    pages = "091301",
    year = "2003"
}

@article{Pagano:2019tci,
    author = "Pagano, L. and Delouis, J. -M. and Mottet, S. and Puget, J. -L. and Vibert, L.",
    title = "{Reionization optical depth determination from Planck HFI data with ten percent accuracy}",
    eprint = "1908.09856",
    archivePrefix = "arXiv",
    primaryClass = "astro-ph.CO",
    doi = "10.1051/0004-6361/201936630",
    journal = "Astron. Astrophys.",
    volume = "635",
    pages = "A99",
    year = "2020"
}

@article{deBelsunce:2021mec,
    author = "de Belsunce, Roger and Gratton, Steven and Coulton, William and Efstathiou, George",
    title = "{Inference of the optical depth to reionization from low multipole temperature and polarization Planck data}",
    eprint = "2103.14378",
    archivePrefix = "arXiv",
    primaryClass = "astro-ph.CO",
    doi = "10.1093/mnras/stab2215",
    journal = "Mon. Not. Roy. Astron. Soc.",
    volume = "507",
    number = "1",
    pages = "1072--1091",
    year = "2021"
}

@article{gelman1996posterior,
  author = {Gelman, Andrew and Meng, Xiao-Li and Stern, Hal},
  journal = {Statistica sinica},
  pages = {733--760},
  publisher = {JSTOR},
  title = {Posterior predictive assessment of model fitness via realized discrepancies},
  year = 1996
}

@article{Efstathiou:2024dvn,
    author = "Efstathiou, George",
    title = "{Challenges to the {\ensuremath{\Lambda}}CDM cosmology}",
    eprint = "2406.12106",
    archivePrefix = "arXiv",
    primaryClass = "astro-ph.CO",
    doi = "10.1098/rsta.2024.0022",
    journal = "Phil. Trans. Roy. Soc. Lond. A",
    volume = "383",
    number = "2290",
    pages = "20240022",
    year = "2025"
}

@article{Genesini:2026lmg,
    author = "Genesini, Valentina and Galloni, Giacomo and Pagano, Luca and Campeti, Paolo and Lattanzi, Massimiliano",
    title = "{Cross-spectra likelihood for robust $\tau$ constraints from all satellite polarisation data}",
    eprint = "2603.22454",
    archivePrefix = "arXiv",
    primaryClass = "astro-ph.CO",
    month = "3",
    year = "2026"
}

@article{tesso2026,
    author        = "Tesso, Herman and Vehtari, Aki",
    title         = "{LOO-PIT predictive model checking}",
    eprint        = "2603.02928",
    archivePrefix = "arXiv",
    primaryClass  = "stat.ME",
    year          = "2026"
}

@article{Fan:2006dp,
    author = "Fan, Xiao-Hui and Carilli, C. L. and Keating, Brian G.",
    title = "{Observational constraints on cosmic reionization}",
    eprint = "astro-ph/0602375",
    archivePrefix = "arXiv",
    doi = "10.1146/annurev.astro.44.051905.092514",
    journal = "Ann. Rev. Astron. Astrophys.",
    volume = "44",
    pages = "415--462",
    year = "2006"
}

@article{McGreer:2014qwa,
    author = "McGreer, Ian and Mesinger, Andrei and D'Odorico, Valentina",
    title = "{Model-independent evidence in favour of an end to reionization by $z \approx$ 6}",
    eprint = "1411.5375",
    archivePrefix = "arXiv",
    primaryClass = "astro-ph.CO",
    doi = "10.1093/mnras/stu2449",
    journal = "Mon. Not. Roy. Astron. Soc.",
    volume = "447",
    number = "1",
    pages = "499--505",
    year = "2015"
}

@article{Durovcikova:2024nzi,
    author = "{\v{D}}urov{\v{c}}{\'\i}kov{\'a}, Dominika and Eilers, Anna-Christina and Chen, Huanqing and Satyavolu, Sindhu and Kulkarni, Girish and Simcoe, Robert A. and Keating, Laura C. and Haehnelt, Martin G. and Ba{\~n}ados, Eduardo",
    title = "{Chronicling the Reionization History at 6 {\ensuremath{\lesssim}} z {\ensuremath{\lesssim}} 7 with Emergent Quasar Damping Wings}",
    eprint = "2401.10328",
    archivePrefix = "arXiv",
    primaryClass = "astro-ph.CO",
    doi = "10.3847/1538-4357/ad4888",
    journal = "Astrophys. J.",
    volume = "969",
    number = "2",
    pages = "162",
    year = "2024"
}

@article{Robertson:2015uda,
    author = "Robertson, Brant E. and Ellis, Richard S. and Furlanetto, Steven R. and Dunlop, James S.",
    title = "{Cosmic Reionization and Early Star-forming Galaxies: a Joint Analysis of new Constraints From Planck and the Hubble Space Telescope}",
    eprint = "1502.02024",
    archivePrefix = "arXiv",
    primaryClass = "astro-ph.CO",
    doi = "10.1088/2041-8205/802/2/L19",
    journal = "Astrophys. J. Lett.",
    volume = "802",
    number = "2",
    pages = "L19",
    year = "2015"
}

@article{Bouwens:2015vha,
    author = "Bouwens, R. J. and Illingworth, G. D. and Oesch, P. A. and Caruana, J. and Holwerda, B. and Smit, R. and Wilkins, S.",
    title = "{Reionization after Planck: The Derived Growth of the Cosmic Ionizing Emissivity now matches the Growth of the Galaxy UV Luminosity Density}",
    eprint = "1503.08228",
    archivePrefix = "arXiv",
    primaryClass = "astro-ph.CO",
    doi = "10.1088/0004-637X/811/2/140",
    journal = "Astrophys. J.",
    volume = "811",
    number = "2",
    pages = "140",
    year = "2015"
}

@article{Planck:2016mks,
    author = "Adam, R. and others",
    collaboration = "Planck",
    title = "{Planck intermediate results. XLVII. Planck constraints on reionization history}",
    eprint = "1605.03507",
    archivePrefix = "arXiv",
    primaryClass = "astro-ph.CO",
    doi = "10.1051/0004-6361/201628897",
    journal = "Astron. Astrophys.",
    volume = "596",
    pages = "A108",
    year = "2016"
}

@article{SPT:2020psp,
    author = "Reichardt, C. L. and others",
    collaboration = "SPT",
    title = "{An Improved Measurement of the Secondary Cosmic Microwave Background Anisotropies from the SPT-SZ + SPTpol Surveys}",
    eprint = "2002.06197",
    archivePrefix = "arXiv",
    primaryClass = "astro-ph.CO",
    reportNumber = "FERMILAB-PUB-20-399-AE",
    doi = "10.3847/1538-4357/abd407",
    journal = "Astrophys. J.",
    volume = "908",
    number = "2",
    pages = "199",
    year = "2021"
}

@article{MacCrann:2024ahs,
    author = "MacCrann, Niall and others",
    title = "{The Atacama Cosmology Telescope: reionization kSZ trispectrum methodology and limits}",
    eprint = "2405.01188",
    archivePrefix = "arXiv",
    primaryClass = "astro-ph.CO",
    doi = "10.1093/mnras/stae1746",
    journal = "Mon. Not. Roy. Astron. Soc.",
    volume = "532",
    number = "4",
    pages = "4247--4260",
    year = "2024"
}

@article{Herold:2024enb,
    author = "Herold, Laura and Ferreira, Elisa G. M. and Heinrich, Lukas",
    title = "{Profile likelihoods in cosmology: When, why, and how illustrated with {\ensuremath{\Lambda}}CDM, massive neutrinos, and dark energy}",
    eprint = "2408.07700",
    archivePrefix = "arXiv",
    primaryClass = "astro-ph.CO",
    doi = "10.1103/PhysRevD.111.083504",
    journal = "Phys. Rev. D",
    volume = "111",
    number = "8",
    pages = "083504",
    year = "2025"
}

@article{wald1943tests,
 ISSN = {00029947, 10886850},
 URL = {http://www.jstor.org/stable/1990256},
 author = {Wald, Abraham},
 journal = {Transactions of the American Mathematical Society},
 number = {3},
 pages = {426--482},
 publisher = {American Mathematical Society},
 title = {Tests of Statistical Hypotheses Concerning Several Parameters When the Number of Observations is Large},
 urldate = {2026-05-31},
 volume = {54},
 year = {1943}
}

@article{AtacamaCosmologyTelescope:2025blo,
    author = "Louis, Thibaut and others",
    collaboration = "Atacama Cosmology Telescope",
    title = "{The Atacama Cosmology Telescope: DR6 power spectra, likelihoods and {\ensuremath{\Lambda}}CDM parameters}",
    eprint = "2503.14452",
    archivePrefix = "arXiv",
    primaryClass = "astro-ph.CO",
    reportNumber = "FERMILAB-PUB-25-0071-PPD",
    doi = "10.1088/1475-7516/2025/11/062",
    journal = "JCAP",
    volume = "11",
    pages = "062",
    year = "2025"
}

@article{Tristram:2023haj,
    author = "Tristram, M. and others",
    title = "{Cosmological parameters derived from the final Planck data release (PR4)}",
    eprint = "2309.10034",
    archivePrefix = "arXiv",
    primaryClass = "astro-ph.CO",
    doi = "10.1051/0004-6361/202348015",
    journal = "Astron. Astrophys.",
    volume = "682",
    pages = "A37",
    year = "2024"
}

@article{Tristram:2025you,
    author = "Tristram, M. and Douspis, M. and Gorce, A. and Henrot-Versill{\'e}, S. and Hergt, L. T. and Ilic, S. and McBride, L. and Mu{\~n}oz-Echeverr{\'\i}a, M. and Pointecouteau, E. and Salvati, L.",
    title = "{Combining CMB datasets with consistent foreground modelling}",
    eprint = "2511.04733",
    archivePrefix = "arXiv",
    primaryClass = "astro-ph.CO",
    month = "11",
    year = "2025"
}

@article{Bonici:2023xjk,
    author = "Bonici, Marco and Bianchini, Federico and Ruiz-Zapatero, Jaime",
    title = "{Capse.jl: efficient and auto-differentiable CMB power spectra emulation}",
    eprint = "2307.14339",
    archivePrefix = "arXiv",
    primaryClass = "astro-ph.CO",
    doi = "10.21105/astro.2307.14339",
    month = "7",
    year = "2023"
}

@article{Bonici:2025ltp,
    author = "Bonici, Marco and D'Amico, Guido and Bel, Julien and Carbone, Carmelita",
    title = "{Effort.jl: a fast and differentiable emulator for the Effective Field Theory of the Large Scale Structure of the Universe}",
    eprint = "2501.04639",
    archivePrefix = "arXiv",
    primaryClass = "astro-ph.CO",
    doi = "10.1088/1475-7516/2025/09/044",
    journal = "JCAP",
    volume = "2025",
    number = "09",
    pages = "044",
    year = "2025"
}

@article{DES:2026fyc,
    author = "Abbott, T. M. C. and others",
    collaboration = "DES",
    title = "{Dark Energy Survey Year 6 Results: Cosmological Constraints from Galaxy Clustering and Weak Lensing}",
    eprint = "2601.14559",
    archivePrefix = "arXiv",
    primaryClass = "astro-ph.CO",
    reportNumber = "DES-2025-0929, FERMILAB-PUB-26-0026-PPD",
    month = "1",
    year = "2026"
}

@article{SPT-3G:2025bzu,
    author = "Camphuis, E. and others",
    collaboration = "SPT-3G",
    title = "{SPT-3G D1: CMB temperature and polarization power spectra and cosmology from 2019 and 2020 observations of the SPT-3G main field}",
    eprint = "2506.20707",
    archivePrefix = "arXiv",
    primaryClass = "astro-ph.CO",
    reportNumber = "FERMILAB-PUB-25-0144-PPD",
    doi = "10.1103/7wt3-9v2y",
    journal = "Phys. Rev. D",
    volume = "113",
    number = "8",
    pages = "083504",
    year = "2026"
}

@article{10.1145/3711897,
author = {Fjelde, Tor Erlend and Xu, Kai and Widmann, David and Tarek, Mohamed and Pfiffer, Cameron and Trapp, Martin and Axen, Seth D. and Sun, Xianda and Hauru, Markus and Yong, Penelope and Tebbutt, Will and Ghahramani, Zoubin and Ge, Hong},
title = {Turing.jl: A General-Purpose Probabilistic Programming Language},
year = {2025},
issue_date = {September 2025},
publisher = {Association for Computing Machinery},
address = {New York, NY, USA},
volume = {1},
number = {3},
url = {https://doi.org/10.1145/3711897},
doi = {10.1145/3711897},
journal = {ACM Trans. Probab. Mach. Learn.},
month = aug,
articleno = {14},
numpages = {48}
}

@article{Martin2026,
doi = {10.21105/joss.09889},
url = {https://doi.org/10.21105/joss.09889},
year = {2026},
publisher = {The Open Journal},
volume = {11},
number = {119},
pages = {9889},
author = {Martin, Osvaldo A. and Abril-Pla, Oriol and Deklerk, Jordan and Axen, Seth D. and Carroll, Colin and Hartikainen, Ari and Vehtari, Aki},
title = {ArviZ: a modular and flexible library for exploratory analysis of Bayesian models},
journal = {Journal of Open Source Software}}

@article{self1987asymptotic,
  author  = {Self, Steven G. and Liang, Kung-Yee},
  title   = {Asymptotic Properties of Maximum Likelihood Estimators and
             Likelihood Ratio Tests under Nonstandard Conditions},
  journal = {Journal of the American Statistical Association},
  year    = {1987},
  volume  = {82},
  number  = {398},
  pages   = {605--610},
  doi     = {10.1080/01621459.1987.10478472}
}

@article{feldman1998unified,
  author  = {Feldman, Gary J. and Cousins, Robert D.},
  title   = {Unified Approach to the Classical Statistical Analysis of Small Signals},
  journal = {Physical Review D},
  year    = {1998},
  volume  = {57},
  pages   = {3873--3889},
  doi     = {10.1103/PhysRevD.57.3873},
  eprint  = {physics/9711021},
  archivePrefix = {arXiv}
}

@article{protassov2002statistics,
  author  = {Protassov, Rostislav and van Dyk, David A. and
             Connors, Alanna and Kashyap, Vinay L. and
             Siemiginowska, Aneta},
  title   = {Statistics, Handle with Care: Detecting Multiple Model
             Components with the Likelihood Ratio Test},
  journal = {The Astrophysical Journal},
  year    = {2002},
  volume  = {571},
  number  = {1},
  pages   = {545--559},
  doi     = {10.1086/339856},
  eprint  = {astro-ph/0201547},
  archivePrefix = {arXiv}
}

@article{Wilks:1938dza,
    author = "Wilks, S. S.",
    title = "{The Large-Sample Distribution of the Likelihood Ratio for Testing Composite Hypotheses}",
    doi = "10.1214/aoms/1177732360",
    journal = "Annals Math. Statist.",
    volume = "9",
    number = "1",
    pages = "60--62",
    year = "1938"
}

@article{Kageura:2026ryq,
    author = "Kageura, Yuta and Ouchi, Masami and Naokawa, Fumihiro and Umeda, Hiroya and Matsumoto, Akinori and Harikane, Yuichi and Nakane, Minami and Thai, Tran Thi",
    title = "{A New Constraint on the Optical Depth from the Reionization History Independent of Cosmic Microwave Background Large-scale E-mode Polarization}",
    eprint = "2601.09644",
    archivePrefix = "arXiv",
    primaryClass = "astro-ph.CO",
    doi = "10.3847/1538-4357/ae92fa",
    journal = "Astrophys. J.",
    volume = "1009",
    number = "1",
    pages = "42",
    year = "2026"
}

@article{Rosenberg:2022sdy,
    author = "Rosenberg, Erik and Gratton, Steven and Efstathiou, George",
    title = "{CMB power spectra and cosmological parameters from Planck PR4 with CamSpec}",
    eprint = "2205.10869",
    archivePrefix = "arXiv",
    primaryClass = "astro-ph.CO",
    doi = "10.1093/mnras/stac2744",
    journal = "Mon. Not. Roy. Astron. Soc.",
    volume = "517",
    number = "3",
    pages = "4620--4636",
    year = "2022"
}

@article{Carron:2022eyg,
    author = "Carron, Julien and Mirmelstein, Mark and Lewis, Antony",
    title = "{CMB lensing from Planck PR4~maps}",
    eprint = "2206.07773",
    archivePrefix = "arXiv",
    primaryClass = "astro-ph.CO",
    doi = "10.1088/1475-7516/2022/09/039",
    journal = "JCAP",
    volume = "09",
    pages = "039",
    year = "2022"
}

@article{ACT:2025qjh,
    author = "Qu, Frank J. and others",
    collaboration = "ACT, SPT-3G",
    title = "{Unified and Consistent Structure Growth Measurements from Joint ACT, SPT, and Planck CMB Lensing}",
    eprint = "2504.20038",
    archivePrefix = "arXiv",
    primaryClass = "astro-ph.CO",
    reportNumber = "FERMILAB-PUB-25-0279-PPD",
    doi = "10.1103/k5yr-3h6d",
    journal = "Phys. Rev. Lett.",
    volume = "136",
    number = "2",
    pages = "021001",
    year = "2026"
}

@article{Planck:2016tof,
    author = "Aghanim, N. and others",
    collaboration = "Planck",
    title = "{Planck intermediate results. LI. Features in the cosmic microwave background temperature power spectrum and shifts in cosmological parameters}",
    eprint = "1608.02487",
    archivePrefix = "arXiv",
    primaryClass = "astro-ph.CO",
    doi = "10.1051/0004-6361/201629504",
    journal = "Astron. Astrophys.",
    volume = "607",
    pages = "A95",
    year = "2017"
}

@article{Calabrese:2008rt,
    author = "Calabrese, Erminia and Slosar, Anze and Melchiorri, Alessandro and Smoot, George F. and Zahn, Oliver",
    title = "{Cosmic Microwave Weak lensing data as a test for the dark universe}",
    eprint = "0803.2309",
    archivePrefix = "arXiv",
    primaryClass = "astro-ph",
    doi = "10.1103/PhysRevD.77.123531",
    journal = "Phys. Rev. D",
    volume = "77",
    pages = "123531",
    year = "2008"
}

@article{Karim:2026jcx,
    author = "Karim, Tanveer and Speagle, Joshua S. and Hlo{\v{z}}ek, Ren{\'e}e",
    title = "{Model Predictive Scoring Shows Specific BAO Observations (not SNIa) Drives $w_0w_a$ Tension}",
    eprint = "2609.04334",
    archivePrefix = "arXiv",
    primaryClass = "astro-ph.CO",
    month = "9",
    year = "2026"
}

@article{DES:2026bft,
    author = "Doux, C. and others",
    collaboration = "DES",
    title = "{Dark Energy Survey Year 6 Results: fast and interpretable posterior predictive checks for correlated cosmic probes}",
    eprint = "2610.03447",
    archivePrefix = "arXiv",
    primaryClass = "astro-ph.CO",
    reportNumber = "FERMILAB-PUB-26-0659-PPD",
    month = "10",
    year = "2026"
}

@article{Planck:2015mym,
    author = "Ade, P. A. R. and others",
    collaboration = "Planck",
    title = "{Planck 2015 results. XV. Gravitational lensing}",
    eprint = "1502.01591",
    archivePrefix = "arXiv",
    primaryClass = "astro-ph.CO",
    doi = "10.1051/0004-6361/201525941",
    journal = "Astron. Astrophys.",
    volume = "594",
    pages = "A15",
    year = "2016"
}

@article{Pan:2014xua,
    author = "Pan, Z. and Knox, L. and White, M.",
    title = "{Dependence of the Cosmic Microwave Background Lensing Power Spectrum on the Matter Density}",
    eprint = "1406.5459",
    archivePrefix = "arXiv",
    primaryClass = "astro-ph.CO",
    doi = "10.1093/mnras/stu1971",
    journal = "Mon. Not. Roy. Astron. Soc.",
    volume = "445",
    number = "3",
    pages = "2941--2945",
    year = "2014"
}

@article{liu2018cauchycombinationtestpowerful,
      title={Cauchy combination test: a powerful test with analytic p-value calculation under arbitrary dependency structures}, 
      author={Yaowu Liu and Jun Xie},
      year={2018},
      eprint={1808.09011},
      archivePrefix={arXiv},
      primaryClass={stat.ME},
      url={https://arxiv.org/abs/1808.09011}, 
}

@article{DES:2026jmi,
    author = "Abbott, T. M. C. and others",
    collaboration = "DES",
    title = "{Constraints on Dynamical Dark Energy from Multiple Probes in the Full Dark Energy Survey}",
    eprint = "2605.27221",
    archivePrefix = "arXiv",
    primaryClass = "astro-ph.CO",
    reportNumber = "DES-2026-0979, FERMILAB-PUB-26-0306-PPD",
    month = "5",
    year = "2026"
}

@article{Elbers:2024sha,
    author = "Elbers, Willem and Frenk, Carlos S. and Jenkins, Adrian and Li, Baojiu and Pascoli, Silvia",
    title = "{Negative neutrino masses as a mirage of dark energy}",
    eprint = "2407.10965",
    archivePrefix = "arXiv",
    primaryClass = "astro-ph.CO",
    doi = "10.1103/PhysRevD.111.063534",
    journal = "Phys. Rev. D",
    volume = "111",
    number = "6",
    pages = "063534",
    year = "2025"
}
\end{document}